\documentclass[sigplan,10pt, nonacm]{acmart}
\AtBeginDocument{%
  }

\setcopyright{acmlicensed}   
\copyrightyear{2027}
\acmYear{2027}
\acmDOI{TODO.DOI}            
\acmConference[PPoPP '27]{TODO: conference title from the rights
  confirmation email}{TODO: dates}{TODO: location}

\acmISBN{TODO-ISBN}       

\usepackage{algorithm}
\usepackage{algorithmic}
\newtheorem{theorem}{Theorem}[section]
\newtheorem{claim}[theorem]{Claim}
\newtheorem{observation}[theorem]{Observation}
\usepackage{enumitem}
\usepackage{graphicx}
\usepackage{xr}
\usepackage{amsmath,amsthm}
\usepackage{placeins}
\usepackage{tabularx}
\usepackage{array}

\newcommand{\mref}[1]{\ref{#1}}
\newcommand{\sref}[1]{\ref{#1}}

\newcommand{\bfs}{\texttt{blockUntilInactive}}
\newcommand{\var}[1]{\ensuremath{\mathit{#1}}}
\newcommand{\LSB}{\operatorname{LSB}}

\newcommand{\conf}[2]{$C_{t_{\var{#1}}(E,#2)}$}
\newcommand{\step}[2]{step $t_{\var{#1}}(E,#2)$}

\newcommand{\FAA}{\textsc{F\!\&\!A}}

\newcommand{\PROCEDURE}[1]{%
  \STATE \textbf{Procedure} #1:%
  \begin{ALC@g}%
}

\newcommand{\PROCEDUREREQ}[2]{%
  \STATE \textbf{Procedure} #1: \COMMENT{Require: #2}%
  \begin{ALC@g}%
}

\newcommand{\ENDPROCEDURE}{\end{ALC@g} \item []}

\begin{document}

\title{Dynamic Barriers with Idle Time: Coordinating Explicit Phase Transitions under Dynamic Membership}

\author{Niv Sulimany}
\email{sulimany.niv@campus.technion.ac.il}
\orcid{0009-0002-2900-9204} 
\affiliation{%
  \institution{Technion - Israel Institute of Technology} 
  \city{Haifa}
  \country{Israel}
}

\author{Tomer Cory}
\email{tomer.cory@campus.technion.ac.il}
\orcid{0009-0008-6977-0341} 
\affiliation{%
  \institution{Technion - Israel Institute of Technology} 
  \city{Haifa}
  \country{Israel}
}

\author{Erez Petrank}
\email{erez@cs.technion.ac.il}
\orcid{0000-0002-6353-956X} 
\affiliation{%
  \institution{Technion - Israel Institute of Technology}
  \city{Haifa}
  \country{Israel}
}





\begin{abstract}
Concurrent garbage collectors coordinate phase transitions with program threads through \emph{safepoint polling}, yet their synchronization requirements have not previously been rigorously formalized.
We introduce a new synchronization abstraction, called a \emph{dynamic barrier with idle time}, that captures these requirements. Unlike existing dynamic barriers, it supports explicitly triggered phase transitions separated by arbitrarily long idle periods. We formally define the abstraction, present an implementation, prove its correctness and progress properties, and discuss additional applications beyond garbage collection.
\end{abstract}




\maketitle

\section{Introduction}

Many concurrent garbage-collection (GC) algorithms execute as a sequence of phases, such as root discovery, marking, relocation, and reclamation~\cite{garbage_collection_handbook}. Each phase relies on specific invariants concerning the state of the heap and the cooperation of application threads\footnote{Program threads typically cooperate by executing GC code while modifying the heap (a \emph{write barrier}) or while reading the heap (a \emph{read barrier}). They may also report root pointers at designated points during the collection cycle.}. Consequently, transitions between phases require global coordination to ensure that all threads observe a consistent collector state and cooperate as required. In many managed runtimes, this coordination is achieved through \emph{GC safepoints}~\cite[Chapter~11]{garbage_collection_handbook}.

When the runtime needs to transition to a new GC phase, it must coordinate the transition with all running threads. Each thread is required to reach a safe state, typically at a method boundary or loop back edge, where it is not in the middle of an operation that could violate the collector's invariants. Runtimes commonly implement this coordination through \emph{safepoint polling}. Polling checks are inserted at selected points in the code, such as method exits and loop back edges. When a thread reaches such a point while a safepoint has been requested, it cooperates with the collector, allowing the phase transition to proceed safely.

Collector correctness requires every thread to access memory according to the rules of the current collection phase. This requirement also applies to threads created while a collection is in progress: before accessing managed memory, a newly created thread must learn the current phase and begin operating according to its rules.

More generally, garbage collection requires a mechanism for propagating phase changes across a dynamically changing set of participants while ensuring that no thread continues to execute according to an outdated phase. This requirement is independent of the particular collection strategy and is especially relevant to modern collectors that perform most of their work concurrently with application threads~\cite{g1, lxr, 10.1145/2972206.2972210, zgc}.

Supporting phase transitions concurrently with thread creation and termination requires ensuring that newly created threads do not begin executing according to an outdated phase, while terminating threads do not unnecessarily delay the transition once they no longer contribute to the collector’s view of the system. Consequently, phase transitions require coordination not only among currently active threads, but also with threads that join or leave while the transition is in progress.

Existing runtimes employ various mechanisms to deal with dynamic thread creation and termination. A common approach used by HotSpot~\cite{hotspot_vm, hotspot_threads_lock} is to acquire, before initiating the phase transition, a global lock that protects the set of Java threads. This fixes the set of participating threads while the runtime establishes the safepoint and transitions to the next garbage-collection phase. However, this approach introduces interference in both directions. If a thread-start or thread-termination operation holds the lock, it may delay the orchestrator of the phase transition from acquiring the lock and initiating the transition. Conversely, once the orchestrator acquires the lock, newly created threads cannot start and terminating threads cannot complete the termination protocol until the transition finishes and the lock is released. Under this approach, the global lock avoids the complexity of coordinating phase transitions with a dynamically changing set of participants, but this is done by serializing phase-transition initiation with thread creation and termination.

Garbage-collection phase transitions provide our primary motivating example, but similar scenarios arise in other settings, such as dynamic software updating and runtime reconfiguration or the computation of aggregate queries over concurrent data structures, as detailed below. In all these settings, the system executes in a phase for an arbitrarily long period before an orchestrator explicitly initiates a transition. Once the transition begins, all relevant threads must cross a common phase boundary before it can complete. At the same time, threads may be created or terminated concurrently with the transition, requiring the synchronization protocol to coordinate the phase change with a dynamically changing participant set.

This form of global coordination is closely related to
\emph{barrier synchronization}. Barrier synchronization is a widely used technique that supports higher-level abstractions, including fork-join parallelism and CUDA kernel synchronization. Barriers let processes coordinate execution in phases by ensuring that all processes wait until every process has completed its work in phase $p$ before any process can begin execution in phase $p+1$~\cite{MISRA1991101,10.1145/103727.103729, 10.5555/2385452}.

Traditional implementations of barrier synchronization assume that the set of cooperating processes is statically predetermined. A large body of work has studied efficient implementations of such barriers, focusing on reducing contention and improving scalability through techniques such as hierarchical and tree-based organizations~\cite{10.1007/BF02577741,10.1145/103727.103729}.

Another line of research has focused on relaxing the assumption of a fixed participant set through the notion of a \emph{dynamic barrier}. In a dynamic barrier, processes may join the set of participating processes using a registration operation and later leave that set when they are no longer required to participate in future phase transitions. This flexibility is attractive in modern concurrent systems because the set of active processes often changes over time, and it has motivated substantial research on dynamic barrier algorithms~\cite{5161071, 10.1007/11539452_28, c++csp2, 10.1145/1375527.1375568, 10.1007/978-3-319-43659-3_30, 10.1007/978-3-642-17679-1_13, Welch2005MobileBF}.

While dynamic barriers allow the participant set to change over time, phase transitions are still driven by barrier participation: the phase advances once the required participants have arrived. Consequently, they do not support the GC phase-transition setting, where an externally triggered phase transition may occur after an arbitrarily long idle period. In the GC setting, processes repeatedly poll for a pending phase transition at cooperation points without initiating or waiting for one. A phase transition begins only when it is explicitly requested.

A seemingly simple approach is to augment an existing dynamic barrier with a flag indicating whether synchronization is currently required. When the flag is set, processes would participate in the barrier as usual; otherwise, they would continue execution without waiting. Unfortunately, this approach does not yield a correct solution. The decision whether a process should participate in a phase transition cannot be made independently of the barrier's internal state, since processes may join, leave, or arrive at the barrier concurrently with changes to the flag. As a result, the activity state must be tightly integrated with the synchronization protocol itself. We elaborate on this issue in Section~\ref{sec-naive}.

To rigorously address these challenges in the setting of GC phase transitions, we introduce the \emph{dynamic barrier with idle time}, a synchronization abstraction designed for coordinating explicitly triggered phase transitions in systems with dynamic membership. The barrier interface provides four operations. Processes may register with and leave the barrier using \texttt{register()} and \texttt{leave()}, respectively. A participating process cooperates in a phase transition by invoking \texttt{await()}, while a new \texttt{trigger()} operation explicitly initiates a phase transition.

In a garbage-collection setting, a collector thread may initiate a new collection phase by invoking \texttt{trigger()}. Application threads cooperate with the transition by invoking \texttt{await()}, while newly created and terminating threads invoke \texttt{register()} and \texttt{leave()}, respectively. To wait for all application threads to cooperate, the collector may itself register with the barrier and invoke \texttt{await()} after calling \texttt{trigger()}. The barrier coordinates these operations even when thread creation, termination, and phase transitions occur concurrently.

This separation between transition initiation and participant cooperation creates new synchronization challenges in the presence of concurrent registration and deregistration. Because phase transitions are explicitly triggered and may be separated by arbitrarily long idle periods, the classical safety and progress properties of barriers~\cite{MISRA1991101} do not adequately capture the semantics of the dynamic barrier with idle time. We therefore reformulate these properties to account for both idle periods and dynamic membership. The resulting definitions are presented in Subsection~\ref{sec:def:safety_progress}.

As mentioned above, the dynamic barrier with idle time was designed with GC phase transitions in mind. However, it is also applicable to other settings that require coordinated transitions between system-wide states. One example is dynamic software updating and runtime reconfiguration. In such systems, a requested change may replace program code, alter the system configuration, or modify the behavior required of running threads while the system continues to execute~\cite{kramer_dynamic_configuration}. Applying such a change safely often requires establishing a clear boundary between the old and new configurations so that no operation observes a partially applied update. Accordingly, dynamic change-management techniques typically bring the relevant threads or components to a quiescent state before performing the update~\cite{kramer_dynamic_change}. For example, Kitsune treats designated update points as an explicitly activated global rendezvous and performs an update only after all relevant threads have reached such a point~\cite{hayden_kitsune}.

A dynamic barrier with idle time provides a natural synchronization mechanism for this setting. An update manager invokes \texttt{trigger()} to initiate an update, while live application threads register with the barrier and invoke \texttt{await()} at designated update points. Threads that terminate invoke \texttt{leave()} to deregister from the barrier.

Another potential application of a dynamic barrier with idle time is the execution of aggregate operations on concurrent data structures~\cite{sela24a,10579241}. In such systems, threads normally execute a fast path for ordinary operations. However, an infrequent aggregate query requires the cooperation of all threads currently accessing the data structure. The aggregate query can therefore trigger a phase transition, causing participating threads to leave the fast path and execute a cooperative slow path. Once all participating threads have reached the slow path, the aggregate query can execute over a consistent view of the data structure.

\paragraph{Contributions.}
The contributions of this work are as follows:
(1) We introduce the \emph{dynamic barrier with idle time}, a new synchronization
abstraction that captures the synchronization pattern underlying safepoint polling in concurrent garbage collectors. It extends dynamic barriers with explicitly triggered phase transitions and support for idle periods. 
(2) We provide a rigorous formal specification of the abstraction, including safety and progress properties that capture the interaction between dynamic membership and idle time. 
(3) We present a single-word implementation of the abstraction and outline why it satisfies the proposed safety and progress properties. We also present a more general multi-word implementation (Appendix~\ref{sec:impl}) and prove that it satisfies these properties (Appendix~\ref{sec:proof-correctness_aux}). 

In addition, Section~\ref{sec:evaluation} reports two microbenchmarks that characterize the overhead of the abstraction.

\paragraph{Organization.}
Section~\ref{sec:perliminaries_form} introduces the computational model used throughout the paper.
Section~\ref{sec:dynamic-barrier} formally defines the dynamic barrier with idle time, including its correctness and progress properties.
Section~\ref{sec-naive} explains why a naive extension of existing dynamic barriers fails.
Section~\ref{sec:first_algorithm} presents a single-word implementation in Java-style pseudocode, Section~\ref{sec:correctness_overview} outlines its correctness, Section~\ref{sec:evaluation} reports the microbenchmark evaluation, Section~\ref{sec:barriers-background} provides related work, and Section~\ref{sec:conclusion} concludes the paper.

Appendix~\ref{sec:impl} presents a more general implementation that does not confine the entire barrier state to a single word, and Appendix~\ref{sec:proof-correctness_aux} proves that it satisfies safety and progress. Appendix~\ref{sec:reduction_standard_barrier} shows how the standard static-barrier interface can be emulated using the operations of the dynamic barrier with idle time. Appendix~\ref{sec:evaluation_full} reports the complete evaluation, Appendix~\ref{app:memory_model} discusses memory-consistency considerations, and Appendix~\ref{sec:enforce_trigger_cond} presents a design for enforcing the precondition of \texttt{trigger}.

\section{Preliminaries}~\label{sec:perliminaries_form}

We consider the asynchronous shared-memory model~\cite{distributed_computing}, consisting of $N$ processes and $m$ shared registers, each accessible by any process. Each process has a private local memory, accessible only to it, as part of its state. Each shared register supports a set of primitives that can be invoked by the processes.

\paragraph{Shared-memory primitives.}
In this paper, we assume that shared registers support the following primitives:
(1) \textsc{Read}$(r)$, which returns the value stored in $r$;
(2) \textsc{Write}$(r,w)$, which sets the value of $r$ to $w$; and
(3) read--modify--write (RMW) operations such as \textsc{FetchAndAdd} (\FAA) and \textsc{CompareAndSwap} (\textsc{CAS}).
Let $v$ denote the value stored in $r$ immediately prior to an RMW operation.
The operation \FAA$(r,\delta)$ atomically updates $r$ to $v+\delta$ and returns $v$.

The operation \textsc{CAS}$(r, \var{old}, \var{new})$ atomically
compares $v$ with $\var{old}$; if $v = \var{old}$, it sets $r$
to $\var{new}$ and returns \textsc{true}, and otherwise
leaves $r$ unchanged and returns \textsc{false}.
Thus, we assume strong CAS semantics, which do not
permit spurious failures. We use a Boolean-returning
CAS since the algorithms only require knowing whether
the operation succeeded.

The asynchronous shared-memory model allows multiple
processes to execute simultaneously. Since shared-memory
primitives are atomic, concurrent executions can be
represented as interleavings of atomic steps, without
assuming that the processes themselves execute sequentially.

\paragraph{Configurations}  
A \textsl{Configuration} $C$ is a vector:
\[
C = (q_1, q_2, \dots, q_N, r_1, r_2, \dots, r_m),
\]
where $q_i$ is the state of process $p_i$, and $r_j$ is the value of register $r_j$.  
In the \textsl{initial configuration} $C_0$, all processes are in their \textsl{initial states}, and all registers hold their \textsl{initial values}.  

\paragraph{Steps}  
A \textsl{step} is a single atomic action by a process $p_i$:
\begin{enumerate}
    \item Select a shared register $r_j$ and an operation.
    \item Perform the operation on $r_j$.
    \item Update the local state from $q_i$ to $q_i'$ based on the transition function and the operation's return value.
\end{enumerate}

\begin{definition}[Execution segment]  
An \textsl{execution segment} is a finite or infinite sequence:
$$
C_n, e_{n+1}, C_{n+1}, e_{n+2}, C_{n+2}, e_{n+3}, \dots
$$
where each $C_k$ is a configuration, and each $e_k$ is the index of the process taking the step.  
If $e_k = i$ and process $p_i$ in $C_{k-1}$ is to operate next on register $r_j$, then $C_k$ reflects only the resulting changes to $p_i$'s state and the value of $r_j$.
\end{definition}

\begin{definition}[Execution]  
An \textsl{execution} is an execution segment starting from an initial configuration.
\end{definition}

\begin{definition} [Wait-freedom]
An algorithm is \emph{wait-free} if every operation completes after a finite number of steps by the process that invoked it.  
\end{definition}

\paragraph{Memory-consistency model.}
The model above is sequentially consistent: every \textsc{Read},
\textsc{Write}, and RMW operation is an atomic step, and all steps are
totally ordered. The algorithms and their proofs assume this model, and
the pseudocode is independent of any particular programming language.
Real hardware provides weaker guarantees. Under x86-TSO, the
single-word algorithm of Section~\ref{sec:first_algorithm} nevertheless
requires no explicit memory fence, since every plain store it performs
is followed by a locked RMW instruction, which acts as a fence. Under
weaker memory models, the shared accesses must be given sequentially
consistent ordering, for example through volatile accesses in Java.
Appendix~\ref{app:memory_model} discusses these considerations in more detail.

\section{Dynamic Barrier with Idle Time}\label{sec:dynamic-barrier}

Informally, the barrier alternates between idle periods and phase
transitions. Processes join and leave the set of participants using
\texttt{register} and \texttt{leave}; a participating process is called
\emph{active}. While the barrier is idle, or \emph{inactive}, all active
processes execute in the same phase, and \texttt{await}, the polling
operation that processes invoke at their cooperation points, returns
immediately. A transition from phase $p$ to phase $p+1$ begins when a
process invokes \texttt{trigger}, which advances the barrier's phase and
makes the barrier \emph{active}. From that point on, an \texttt{await}
by a process still in phase $p$ advances that process to phase $p+1$ and
blocks it. After every active process has either cooperated in this way
or left, the barrier is eventually \emph{deactivated}: all blocked
processes resume in phase $p+1$, and a new idle period begins. The
remainder of this section makes these notions precise. Note that
``active'' is used in two senses: a process is active while it is
registered, and the barrier is active while a transition is in progress.

We now present the abstract data type for a dynamic barrier with idle time. The barrier state consists of:
\begin{itemize}
    \item $\var{Phase}$: Integer representing the current barrier phase.
        \item $\var{LocalPhase}$: Sequence of phase numbers, one per process participating in synchronization.
    \item $\var{Active}$: Boolean flag indicating whether processes should be blocked by the barrier.
    \item $\var{Size}$: Number of processes currently participating in barrier synchronization.

   \item $\var{Remaining}$: Number of active processes whose cooperation is still required for completing the current phase transition. It is $0$ while the barrier is inactive.

\end{itemize}

The initial state is $Q_0 = (0,0^\mathbb{N}, \var{false}, 0,  0)$.  

\subsection{Naming Conventions}

\begin{definition}[Active, operating, engaged process]
A process $p_i$ is \textsl{active} in configuration $C$ of execution $E$ if it has incremented the barrier's $\var{Size}$ prior to $C$ and has not decremented it at any point between that increment and $C$; otherwise it is \textsl{inactive}.
Among active processes, we distinguish two disjoint roles: an \textsl{operating} process, which is about to execute its own code outside the barrier methods, and an \textsl{engaged} process, which is about to execute part of a barrier operation.
\end{definition}

\begin{definition}[Process local phase]
The \textsl{local phase} of an active process $p_i$ in configuration $C$ is the value $\var{LocalPhase}_i$ in $C$.  
We say that $p_i$ \textsl{executes in phase $p$} in $C$ if its local phase is $p$ in that configuration.
\end{definition}

\begin{definition}[Active barrier]\label{def:barrier.active}
A barrier is \textsl{active} in configuration $C$ if the $\var{Active}$ flag is $\var{True}$; otherwise it is \textsl{inactive}.
\end{definition}

\begin{definition}[Barrier deactivation]
For each execution $E$ and each $p \in \mathbb{N}$, the \textsl{deactivation step} of Phase $p$ is the step that changes the barrier's $\var{Active}$ flag from $\var{True}$ to $\var{False}$ while the $\var{Phase}$ value is $p$.
\end{definition}

We intentionally refrain from specifying the exact moment at which the barrier must be deactivated, leaving this choice to the implementation.
Nevertheless, safety imposes a lower bound on the deactivation time, while progress ensures that deactivation eventually occurs.
Formal definitions of safety and progress are given in Subsection~\ref{sec:def:safety_progress}.

\begin{definition}[Admissible execution]
\label{def:admissible_exec}
An execution $E$ is called \emph{admissible} if infinitely many steps in $E$ execute instructions of pending barrier operations.
\end{definition}

\begin{definition}[Execution segment per phase]  
Given an execution $E$, let $E(p)$ denote the execution segment in which the barrier's $\var{Phase}$ value equals $p$ (i.e., the consecutive sequence of configurations with $\var{Phase} = p$).  
As we will see from the operation definitions, $\var{Phase}$ increases monotonically, so each $E(p)$ is unique and well-defined.
\end{definition}

\subsection{Barrier Operations}

\begin{table*}[!t]
  \footnotesize
  \centering
  \setlength{\tabcolsep}{6pt}
  \renewcommand{\arraystretch}{0.95}
  \caption{Dynamic barrier with idle time: operations.}
  \label{tab:barrier_ops}
  \begin{tabularx}{\textwidth}{@{}
      l
      >{\raggedright\arraybackslash}p{0.16\textwidth}
      >{\raggedright\arraybackslash}p{0.20\textwidth}
      >{\raggedright\arraybackslash}X
    @{}}
    \toprule
    \textbf{Op.} &
    \textbf{Purpose} &
    \textbf{Precondition} &
    \textbf{Effect} \\
    \midrule

    \textsc{Register} &
    Join synchronization set &
    Process inactive &
    Mark the process active; $\var{Size} \gets \var{Size}+1$; assign its local phase. \\
    \cmidrule(lr){1-4}

    \textsc{Leave} &
    Exit synchronization set &
    Process active &
    Mark the process inactive; $\var{Size} \gets \var{Size}-1$; if its cooperation is still required: $\var{Remaining} \gets \var{Remaining}-1$. \\
    \cmidrule(lr){1-4}

    \textsc{Await} &
    Cooperate with barrier &
    Process active &
    If active: local phase $\gets$ local phase $+1$; $\var{Remaining} \gets \var{Remaining}-1$; wait. \\ & & & Otherwise: return immediately. \\
    \cmidrule(lr){1-4}

    \textsc{Trigger} &
    Initiate a phase transition &
    No trigger is pending; barrier inactive &
    $\var{Phase} \gets \var{Phase}+1$; $\var{Remaining} \gets$ number of processes required to cooperate;
    $\var{Active} \gets \var{True}$. \\

    \bottomrule
  \end{tabularx}
\end{table*}

The dynamic barrier with idle time relaxes the static-barrier constraint that the set of participating processes is fixed. Processes may join or leave at any time. Synchronization occurs through \texttt{await}, while barrier-phase advancement is initiated through \texttt{trigger}. 

Table~\ref{tab:barrier_ops} provides a compact overview of the four barrier operations, including their purpose, preconditions, and effects. Each operation is formally defined in the remainder of this subsection.

In addition to these four synchronization operations, we assume read-only accessors for obtaining the current phase and the calling process’s local phase. These accessors are omitted from Table~\ref{tab:barrier_ops} for brevity. When wraparound is supported, phase-accessor operations return the corresponding phase values modulo the number of supported phases.

\begin{definition}[Register]
\texttt{register} adds the calling process to the set of synchronizing processes, increments $\var{Size}$, and assigns it a local phase.  

Precondition: $p_i$ is inactive.  
Postcondition: $p_i$ becomes active.
\end{definition}

A key challenge in designing \texttt{register()} is ensuring that the local phase assigned to a registering process is consistent with the local phases of other active processes at the time the operation returns. While a typical implementation of \texttt{register()} blocks when the barrier is active, our definition does not require blocking, provided that the safety and progress conditions defined below are satisfied.

\begin{definition}[Leave]
\texttt{leave()} removes the calling process from the synchronizing set and decrements $\var{Size}$. If the process is still required to cooperate with the current phase transition, \texttt{leave()} also decrements $\var{Remaining}$.  

Precondition: $p_i$ is active.  
Postcondition: $p_i$ becomes inactive.
\end{definition}

The \texttt{leave()} method is expected to be fast and wait-free, as it is invoked when a thread no longer wishes to participate in synchronization. We aim to minimize its execution overhead.

\begin{definition}[Await]
The \texttt{await()} operation allows a process in local phase $p$ to indicate that it is ready to advance to phase $p+1$. If the barrier is active, the invoking process advances its local phase to $p+1$, decrements $\var{Remaining}$, and waits until the barrier becomes inactive. Once the barrier becomes inactive, the process continues execution in its new local phase. If the barrier is inactive, the notification is ignored, and the process returns and continues executing in phase $p$.

Precondition: The invoking process is active.
\end{definition}

Unlike in a standard barrier, \texttt{await()} does not always block. It blocks only if the barrier is active.

The barrier's $\var{Phase}$ advances and becomes active when a process invokes {\tt trigger}.

\begin{definition}[Trigger]
\texttt{trigger()} increments $\var{Phase}$ from $p$ to $p+1$, sets $\var{Remaining}$ to the number of active processes required to cooperate with the new transition, and sets $\var{Active} =$ \textsc{True}. 
It requires that no other process has invoked \texttt{trigger()} for Phase $p$, and that the barrier is inactive when the operation is called.
\end{definition}

The trigger operation advances the system to the next phase by advancing the phase and activating the barrier. Processes may begin operating in the new phase once every process whose cooperation is required for the transition has acknowledged it. We require that trigger not be invoked again until the barrier has been deactivated. 
Initiating a new phase change while a previous one is still in progress is incompatible with the intended use cases. For example, a concurrent garbage collection cannot complete before its initialization phase has finished. Therefore, we do not expect such concurrent invocations to occur in practice, and  assume that trigger is called once per phase. It may be invoked by any thread.  Appendix~\ref{sec:enforce_trigger_cond} presents a design for enforcing this restriction.

\paragraph{Remaining processes.} When a transition is triggered, every active process that is not executing \texttt{register} is required to cooperate with it. Such a process is counted in $\var{Remaining}$ until it notifies the barrier that it is ready to advance its local phase, or leaves. A process that is executing \texttt{register} at that point, or that registers during the transition, is counted only if the implementation requires it to cooperate. Otherwise, it cannot complete registration until the barrier is deactivated.

\paragraph{Idle time.}  
Our definitions do not require {\tt trigger()} to be invoked immediately after deactivation.  
This \textsl{idle time} is a key difference from a standard dynamic barrier.  
Once deactivation occurs, all active processes begin executing in the same local phase.  
The next phase begins only when \texttt{trigger()} is invoked; until then, \texttt{await()} calls will not block as long as processes remain in the current phase.

\subsection{Safety and Progress}\label{sec:def:safety_progress}

A correct implementation must satisfy \textsl{safety} and \textsl{progress}. The definitions presented here for a barrier with idle time are a nontrivial adaptation of the definitions for the traditional static barrier~\cite{MISRA1991101}. The adaptations take into account the potential existence of idle time and dynamic membership.

\begin{definition}[Safety]\label{def:safety}
In any execution, if an active process $q$ is operating in phase $p$, then the following conditions hold: (1) the barrier is either inactive with $\var{Phase}=p$, or active with $\var{Phase}=p+1$, (2) every process executing a pending \texttt{register} operation while $q$ is operating in phase $p$ obtains a local phase of at least $p$ upon completing the operation, and (3) every other active process that is not executing \texttt{register} has local phase at least $p$.
\end{definition}

The safety property requires that all threads must be in the same phase when executing their code (i.e., active and operating). Processes may be in different phases only while executing barrier code. For example, a thread’s local phase may be $p+1$ while it is blocked in the barrier, waiting for other threads in phase $p$ to complete and advance. This rules out situations in which one process operates in phase $p$ while another active process is in a smaller phase, except for local phases for threads during registration. The definition permits additional flexibility while a thread is registering, but the phase assigned by register must be sufficiently recent when the operation completes and the thread resumes ordinary execution.

\paragraph{A remark about linearizability.}
The widely accepted approach for specifying correctness of concurrent computations is linearizability~\cite{10.1145/78969.78972}. However, linearizability is not a natural fit for specifying the barrier operations considered here, because they do not admit a useful sequential specification. For example, an {\tt await} operation invoked in a sequential execution would block indefinitely, since no other process could concurrently cooperate with the barrier and allow it to complete. Therefore, the formalization in this paper specifies the required safety and progress properties directly rather than using linearizability.

\paragraph{Necessary changes for progress.}
The progress condition for static barriers~\cite{MISRA1991101} states that
if all processes have completed phase $k$, for $k \geq 0$, then each process eventually enters phase $k+1$. This condition must be adapted to account for idle time and dynamic membership.
First, completing a phase does not initiate the next phase. A new phase begins only when some process invokes \texttt{trigger}. We therefore distinguish between progress in initiating a phase transition and progress in completing an active transition.
Second, because membership is dynamic, completion depends only on the active processes required to cooperate with the current transition, rather than on a fixed set of processes.

\begin{definition}[Progress]\label{def:progress}
The progress guarantee consists of two separate properties. The first concerns the ability to initiate a new barrier phase, while the second concerns the ability to complete an active barrier phase once all processes required to cooperate with the active phase have indicated readiness to advance.

\noindent {\em Progress on initiation.}
The {\tt trigger} operation is wait-free. Therefore, any process that invokes {\tt trigger} completes the operation in a finite number of its own steps, regardless of the behavior of other processes.

\noindent {\em Progress on completion.}
We say that a barrier implementation satisfies {\em progress on completion} if, in every admissible execution $E$ (see Definition~\ref{def:admissible_exec}), whenever a configuration $C$ satisfies $\var{Phase} = p$, $\var{Active} = \var{True}$, and $\var{Remaining} = 0$, there exists a later step that is the deactivation step of Phase~$p$.
\end{definition}


The two progress guarantees capture different aspects of the barrier. Progress on initiation is unconditional: any invocation of {\tt trigger} must complete regardless of the behavior of other processes, provided that the operation's preconditions are satisfied. In contrast, progress on completion is conditional on reaching a configuration in which no active process is still required to cooperate with the current transition. Before such a configuration is reached, the barrier is not required to deactivate. However, once $\var{Remaining}=0$, the progress guarantee ensures that the barrier is eventually deactivated and that all processes blocked by the barrier can proceed.

The progress guarantees of the barrier rely on active
processes eventually cooperating with it. In practice,
processes may be suspended or delayed by blocking
operations, such as I/O or lock acquisition. Moreover,
a process waiting at the barrier may hold resources
required by other active processes, potentially leading
to deadlock. As with other blocking synchronization
mechanisms, the application or runtime must account for
such interactions. One possible approach is for a process
to invoke \texttt{leave} before entering a potentially
blocking operation and \texttt{register} upon resuming,
provided that it is safe for the process not to
participate in phase transitions during this interval.
Otherwise, additional coordination at the application
or runtime level may be required.

\subsection{An Example}
We now provide an example of a concurrent execution of the dynamic barrier with idle time. The example execution appears in Table~\ref{table:example_exec}.
Consider a system with three processes, $P_1,P_2,P_3$. 
For each invocation, we describe the state after the operation, and indicate whether the invoking process becomes blocked in \texttt{register} or \texttt{await}. 
In this example, any process that registers while the barrier is active is considered blocked. 
The initial state is $(0,\ (0,0,0),\ \var{false},\ 0, \ 0)$, representing $\var{Phase}=0$, $\var{Active}=\var{false}$, $\var{Size}=0$, all local phases equal to $0$, and $\var{Remaining}=0$.

\begin{table}[h] 
\centering
\footnotesize
\renewcommand{\arraystretch}{0.9}
\caption{An example execution of the dynamic barrier with idle time.} \label{table:example_exec}
\begin{tabular}{c c l c c}
\textbf{Step} & \textbf{Process} & \textbf{Operation} & \textbf{New State} & \textbf{Blocked} \\ \hline

0 && \textit{Initially} 
  & $(0,(0,0,0),\var{false},0,0)$ 
  & \\

1 & $P_1$ & \textsc{register}$()$
    & $(0,(0,0,0),\var{false},1,0)$
    & false \\

2 & $P_1$ & \textsc{await}$()$
    & $(0,(0,0,0),\var{false},1,0)$
    & false \\

3 & $P_1$ & \textsc{trigger}$()$
    & $(1,(0,0,0),\var{true},1,1)$
    & \\

4 & $P_2$ & \textsc{register}$()$
    & $(1,(0,1,0),\var{true},2,1)$
    & true \\

5 & $P_1$ & \textsc{await}$()$
    & $(1,(1,1,0),\var{false},2,0)$
    & false \\

6 & $P_3$ & \textsc{register}$()$
    & $(1,(1,1,1), \var{false},3,0)$
    & false \\

7 & $P_2$ & \textsc{trigger}$()$
    & $(2,(1,1,1), \var{true},3,3)$
    & \\

8 & $P_2$ & \textsc{await}$()$
    & $(2,(1,2,1),\var{true},3,2)$
    & true \\

9 & $P_3$ & \textsc{await}$()$
    & $(2,(1,2,2),\var{true},3,1)$
    & true \\

10 & $P_1$ & \textsc{leave}$()$
    & $(2,(1,2,2),\var{false},2,0)$
     \\ \hline
\end{tabular}
\end{table}

It can be observed, for example, that in the first invocation of \texttt{await} by $P_1$ in step 2, the process neither blocks nor updates its phase, since the barrier is inactive. 
The first deactivation occurs in step 5, when $P_1$ invokes \texttt{await} while $P_2$ is already blocked, having registered when the barrier was active. 
Consequently, this invocation of \texttt{await} by $P_1$ causes the barrier to become inactive.

Later, when the barrier phase reaches $2$, process $P_1$ executes \texttt{leave} in step 10. Since $P_1$ is the last process whose cooperation is still required, $\var{Remaining}$ drops to $0$ and the barrier becomes inactive.

\section{Why a Flag-Based Black-Box Extension Fails} \label{sec-naive}

At first glance, it may appear that a dynamic barrier with idle time could be implemented using any existing dynamic barrier, such as~\cite{javaPhaser,10.1145/1375527.1375568}, together with an additional activation flag indicating whether synchronization is currently required. Treating the underlying barrier as a black box, a process executing \texttt{await} would first inspect the flag. If the flag is set, the process would invoke the barrier's \texttt{await} operation; otherwise, it would continue execution without blocking. Unfortunately, this approach is incorrect.

The fundamental problem is that the activation flag and the barrier state are maintained independently. Consider a phase transition that has just completed. The completion of a synchronization phase by the underlying barrier and the clearing of the activation flag are two separate operations. Since the barrier is treated as a black box, they cannot be performed atomically. Therefore, one must precede the other. Clearing the flag before the synchronization completes is incorrect, since processes may incorrectly conclude that synchronization is no longer required while the barrier is still active. On the other hand, if the flag is cleared only after the synchronization completes, there is necessarily an interval during which the barrier has already completed the synchronization while the activation flag still indicates that synchronization is active.

Now consider a process that registers after the barrier has already completed the synchronization and released all participating processes, while the activation flag is still set. Since the synchronization has already completed, the newly registered process should not participate in it. However, because the activation flag still indicates that synchronization is active, a subsequent invocation of \texttt{await} causes the process to invoke the underlying barrier. Shortly thereafter, the activation flag is cleared, indicating that synchronization is no longer active. Subsequent invocations of \texttt{await} by other processes therefore observe the cleared flag and do not cooperate with the underlying barrier. The newly registered process is thus left waiting for the completion of the next synchronization, which can occur only after a future trigger initiates another synchronization phase. Since the system may remain idle for an arbitrarily long period before another synchronization is triggered, this wait may be arbitrarily long, or even indefinite if no further synchronization occurs.

The argument above demonstrates that the activation state cannot be maintained as an independent flag layered on top of an existing dynamic barrier without additional coordination with the barrier's internal state. Instead, it must be incorporated into the synchronization protocol itself. This observation forms the basis of the dynamic barrier with idle time presented in the remainder of the paper.

\section{A Single-word Design} \label{sec:first_algorithm}

In this section, we present a single-word implementation of the dynamic barrier with idle time defined in Section~\ref{sec:dynamic-barrier}. This design employs a single word that stores the entire barrier state and can be modified atomically. The single-word approach simplifies the implementation but imposes limits on the barrier parameters that may become too restrictive in the future. 
For example, the number of cooperating processes is capped at $2^{16}-1$, and the number of execution phases before overflow is limited to $2^{31}$. In Appendix~\ref{sec:impl}, we present a second construction that extends this simple design by distributing the state across three words. This extension is nontrivial and requires careful synchronization between the three components, but it significantly increases the limits: the design supports up to $2^{62}-1$ cooperating processes and $2^{63}$ phase values. The code is written in pseudocode resembling Java and can be implemented in many programming languages. The Java source code is publicly available~\cite{barrier_artifact}. The Java-like syntax is used only for presentation. The algorithms are specified in terms of the atomic shared-memory operations defined in Section~\ref{sec:perliminaries_form}, independently of the Java memory model.

\subsection{The Barrier State}

The following global fields are maintained as properties of the barrier:
\begin{itemize}
    \item \var{phase}: The current barrier phase, initialized to $0$.
    \item \var{sense}: The barrier's sense bit, following traditional implementations of static barriers~\cite{10.1145/103727.103729}. The barrier is active if and only if the least significant bit (\emph{LSB}) of the phase number differs from \var{sense}. The \var{sense} is initialized to $0$.
    \item \var{size}: The current number of active processes, initialized to $0$.
    \item \var{remaining}: The number of active processes at the last execution of \emph{trigger}. This value is decremented each time such a process notifies that it is ready to move to the next phase or leaves. Once it reaches $0$, the barrier can be deactivated for that phase. It is initialized to $0$.
    
\end{itemize}
In addition to the global state, each process stores its abstract $\var{LocalPhase}$ as process-local data in $\var{myPhase}$. Another shared variable, $\var{phaseTransition}$, initialized to $0$, allows registering processes to help complete a concurrent \texttt{trigger} operation.

The implementation state corresponds to the abstract state of
Section~\ref{sec:dynamic-barrier} as follows. $\var{Phase}$ and
$\var{LocalPhase}$ are stored directly, in \var{phase} and in each
process's \var{myPhase}; when phase wraparound is supported,
\var{phase} holds $\var{Phase}$ modulo $2^{31}$.

The abstract $\var{Active}$ flag is not stored; it is encoded by
\var{sense} as described above. Since the entire state is updated
atomically, an explicit active bit would work equally well. We keep
the sense bit because it records the parity of the last phase in which
the barrier was deactivated: a blocked process can test whether the
barrier has been deactivated in its own phase by comparing
\var{sense} with the parity of \var{myPhase}, without comparing
phase numbers. This is convenient for registering processes, whose
local phase may differ from the barrier phase by one, and it keeps the
design uniform with the multi-word design of Appendix~\ref{sec:impl}, in which this difference can occur in
both directions.

The abstract $\var{Size}$ may exceed \var{size}. A \texttt{leave}
first decrements \var{size} and then, if the leaving process was
still required to cooperate with an ongoing transition, decrements
\var{remaining}. A process between these two steps is called
\emph{departing}; it remains abstractly active until the second step.
Thus, $\var{Size} = \var{size} + \var{departing}$, where
$\var{departing}$ denotes the number of departing processes. The
two steps cannot be merged into a single \FAA, because the need for
the second depends on the state returned by the first. Merging them
would require a CAS retry loop, and \texttt{leave} would no longer be
wait-free.

Finally, the abstract $\var{Remaining}$ is stored directly in the field
\var{remaining}. The phase advance sets it to \var{size}, since every
process counted in \var{size} at that step is required to cooperate.

\begin{figure}[h]
  \centering
  \includegraphics[width=\columnwidth]{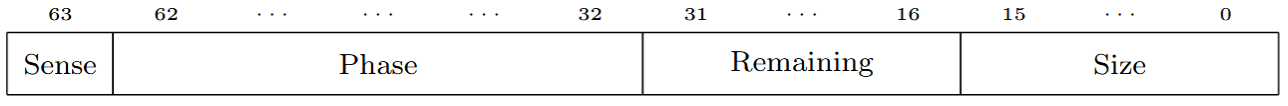}
  \caption{Bit layout of the shared state in the single-word design.}
  \label{fig:simple_word.layout}
  \Description{A picture that shows the layout of the dynamic barrier with idle time variables.}
\end{figure}

We pack all shared variables other than $\var{phaseTransition}$ into a single 64-bit machine word so they can be read and updated atomically. The most significant bit (bit 63) stores \var{sense}; bits 32--62 store \var{phase}; bits 16--31 store \var{remaining}; and the 16 least significant bits (0--15) store \var{size}. We refer to this word as \var{barrierState}. When accessing individual components, we use the notation \var{barrierState}.\var{field} (e.g., \var{barrierState}.\var{size}). Figure~\ref{fig:simple_word.layout} illustrates the bit layout.

To concisely describe values and updates of packed fields, we use a tuple notation. A barrier state is written as \\ $
\langle \var{sense}, \var{phase}, \var{remaining}, \var{size} \rangle$, where each position corresponds to its respective field. The same notation is used to specify per-field parameters for RMW operations. For example, $\FAA(\langle \var{sense}, \var{phase}, \var{remaining}, \var{size} \rangle,\;\langle 0, 3, 0, 1 \rangle)$ denotes a fetch-and-add operation that increments \var{phase} by~3 and \var{size} by~1, leaving the other fields unchanged. In the actual implementation, this corresponds to \\ $\FAA(\var{barrierState},\; 0\cdot 2^{63} + 3\cdot 2^{32} + 0\cdot 2^{16} + 1\cdot 2^{0})$.

\begin{figure}[h]
  \centering
  \includegraphics[width=\columnwidth]{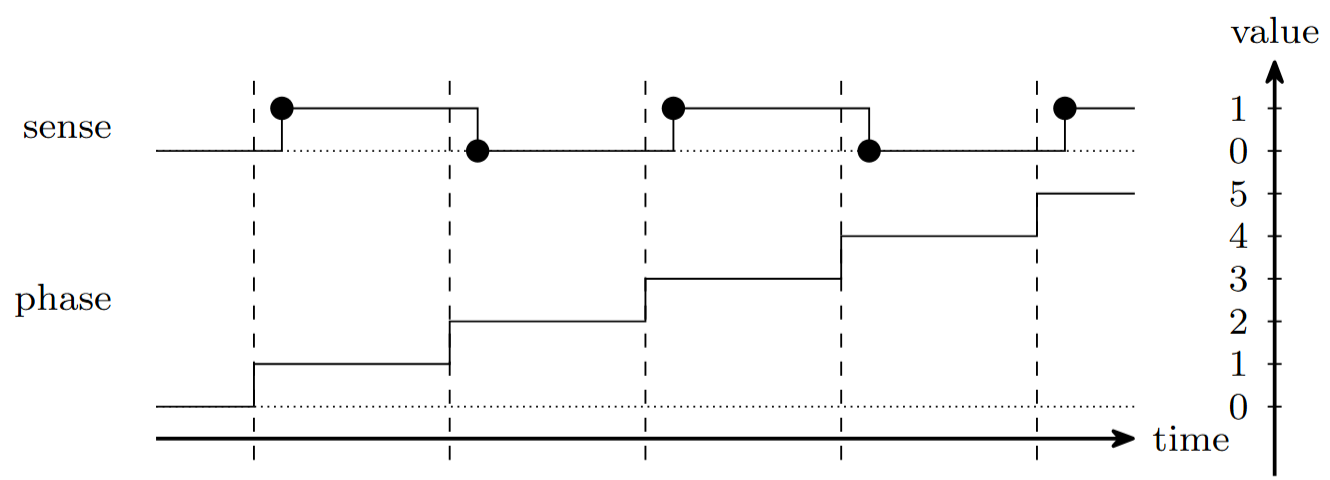}
  \caption{Vertical lines indicate steps where \var{phase} is incremented. Black bullets indicate steps where \var{sense} is flipped. The barrier is inactive when \var{sense} equals the LSB of \var{phase}, and active otherwise.}
  \label{fig:simple_sense-phase}
  \Description{A diagram that shows the values of the \emph{phase} and \emph{sense} variables in an execution.}
\end{figure}

A process that invokes the \emph{trigger} method increments the barrier \var{phase}, thereby activating the barrier. During this increment, it copies the observed value of $\var{size}$ into $\var{remaining}$. Let $Q$ denote the set of active processes reflected in \var{size} at the time of the increment. To satisfy the safety property and prevent premature deactivation of the barrier, all processes in $Q$ must synchronize before the barrier can become inactive in the new phase. Accordingly, the value of \var{size} recorded at the increment of \var{phase} is stored in \var{remaining}, representing the number of processes in $Q$ that have yet to synchronize.

Incrementing \var{phase} immediately causes the \var{sense} bit to differ from $\LSB(\var{phase})$, at which point the barrier becomes active. Each process in $Q$ decrements \var{remaining} upon invoking \texttt{await} or \texttt{leave}. While the barrier remains active, it blocks participating processes that invoke \texttt{await}, as well as newly participating processes that invoke \texttt{register}, until all processes in $Q$ have indicated readiness to advance to the next local phase. Once \var{remaining} reaches zero, the \var{sense} bit is flipped to match $\LSB(\var{phase})$. At this point, the barrier is deactivated, and all active processes may continue execution uninterrupted until \var{phase} is incremented again.

The evolution of the barrier state is illustrated in Figure~\ref{fig:simple_sense-phase}, which depicts how the values of \var{sense} and \var{phase} change over an execution.

\subsection{The Barrier Methods} \label{sec:dynamic_barrier_methods_simple_alg}

We now describe how the barrier operations are implemented. The code for all methods appears in Algorithm~\ref{alg:simple_alg}, and Section~\ref{sec:correctness_overview} outlines its correctness.

\begin{algorithm}[!t]
\caption{Single-word implementation}
\label{alg:simple_alg}

\begingroup
\footnotesize
\renewcommand{\baselinestretch}{0.9}\selectfont
\setlength{\algorithmicindent}{1em}

\begin{algorithmic}[1]

\PROCEDURE{blockUntilInactive}
\label{alg:simple_block_function}
\WHILE{$\LSB(\var{myPhase}) \neq \var{barrierState}.\var{sense}$}
\label{line:simple_block_loop_start_2}
    \STATE $s \gets \var{barrierState}$
    \IF{$s.\var{remaining} = 0$}
    \label{line:simple_block_detect_2}
        \STATE $\var{old} \gets
        \langle \neg \LSB(\var{myPhase}), \var{myPhase}, 0, s.\var{size}\rangle$
        \STATE $\var{new} \gets
        \langle \LSB(\var{myPhase}), \var{myPhase}, 0, s.\var{size}\rangle$
        \STATE $\textsc{CAS}(\var{barrierState},\var{old}, \var{new})$
        \COMMENT{Deactivate barrier}
        \label{line:simple_block_flip_sense_2}
    \ENDIF
\ENDWHILE
\label{line:simple_block_loop_end_2}
\ENDPROCEDURE

\PROCEDURE{helpTrigger}
\label{alg:simple_help_trigger_function}
\STATE $\var{pt} \gets \var{phaseTransition}$
\STATE $s \gets \var{barrierState}$
\WHILE{$\var{pt} = s.\var{phase}+1$}
\label{line:help_trigger_check_if_transition_complete_2}
    \STATE $\var{new} \gets
    \langle s.\var{sense},s.\var{phase}+1,
    s.\var{size},s.\var{size}\rangle$
    \STATE $\textsc{CAS}(\var{barrierState},s,\var{new})$
    \label{line:help_trigger_cas_2}
    \STATE $s \gets \var{barrierState}$
\ENDWHILE
\ENDPROCEDURE

\PROCEDUREREQ{await}{Process must be active}
\label{alg:simple_await_2}
\STATE $s \gets \var{barrierState}$
\IF{$s.\var{sense} = \LSB(s.\var{phase})$}
\label{line:simple_await_check_barrier_phase_2}
    \RETURN
\ENDIF
\STATE $\var{myPhase} \gets \var{myPhase}+1$
\label{line:simple_await_increment_local_phase_2}
\STATE $\FAA(\var{barrierState},\langle 0,0,-1,0\rangle)$
\COMMENT{Decrement \var{remaining}}
\label{line:simple_await_decrease_remaining_2}
\STATE $\var{blockUntilInactive}()$
\label{line:simple_await_wait_2} \COMMENT{Block until the barrier becomes inactive}
\ENDPROCEDURE

\PROCEDUREREQ{leave}{Process must be active}
\label{alg:simple_leave_2}
\STATE $s \gets
\FAA(\var{barrierState},\langle 0,0,0,-1\rangle)$
\COMMENT{Decrement \var{size}}
\label{line:simple_leave_decrease_size}
\IF{$s.\var{phase} \neq \var{myPhase}$}
    \STATE $\FAA(\var{barrierState},\langle 0,0,-1,0\rangle)$ \label{line:simple_leave_decrease_remaining}
\ENDIF
\STATE $s \gets \var{barrierState}$
\IF{$s.\var{remaining} = 0$}
    \STATE $\var{new} \gets
    \langle \LSB(s.\var{phase}),s.\var{phase},
    0,s.\var{size}\rangle$
    \STATE $\textsc{CAS}(\var{barrierState},s,\var{new})$
\ENDIF
\ENDPROCEDURE

\PROCEDURE{trigger}
\label{alg:simple_trigger_2}
\STATE $s \gets \var{barrierState}$
\STATE $\var{phaseTransition} \gets s.\var{phase}+1$
\COMMENT{Announce phase transition}
\label{line:simple_trigger_increment_phase_transition_2}
\STATE $\var{helpTrigger}()$
\label{line:simple_trigger_increment_help_trigger_2}
\STATE $s \gets \var{barrierState}$
\label{line:simple_trigger_get_new_state_2}
\IF{$s.\var{remaining} = 0$}
\label{line:simple_trigger_check_active_threads}
    \STATE $\var{new} \gets
    \langle \LSB(s.\var{phase}),s.\var{phase},
    0,s.\var{size}\rangle$
    \STATE $\textsc{CAS}(\var{barrierState},s,\var{new})$
    \COMMENT{Attempt deactivation}
    \label{line:simple_trigger_flip_sense}
\ENDIF
\ENDPROCEDURE

\PROCEDUREREQ{register}{Process must be inactive}
\label{alg:simple_register_2}
\STATE $s \gets
\FAA(\var{barrierState},\langle 0,0,0,1\rangle)$
\COMMENT{Increment \var{size}}
\label{line:simple_register_increase_size_2}
\STATE $\var{myPhase} \gets s.\var{phase}$
\label{line:simple_register_read_phase_2}
\STATE $\var{helpTrigger}()$
\label{line:simple_register_help_trigger_2}
\STATE $\var{blockUntilInactive}()$
\label{line:simple_register_wait_2} \COMMENT{Block if the barrier is active in $\var{myPhase}$}
\ENDPROCEDURE

\end{algorithmic}
\endgroup
\end{algorithm}

The \texttt{await} method returns immediately if the barrier is inactive. Otherwise, it cooperates with the ongoing transition and blocks until the barrier is deactivated. It starts by reading the barrier state and checking whether $\LSB(\var{phase})\neq \var{sense}$ (Line~\ref{line:simple_await_check_barrier_phase_2}). If the two are equal, the barrier is inactive and the method returns. Otherwise, the process increments $\var{myPhase}$ (Line~\ref{line:simple_await_increment_local_phase_2}). This makes $\var{myPhase}$ equal to the barrier phase, because the local phase of a process that invokes \texttt{await} lags behind the barrier phase by at most one (Section~\ref{sec:correctness_overview}). Equivalently, the process could assign to $\var{myPhase}$ the phase value it has just read from the barrier state. The process then announces its cooperation by decrementing $\var{remaining}$ (Line~\ref{line:simple_await_decrease_remaining_2}) and calls \bfs\ (Line~\ref{line:simple_await_wait_2}), which returns once the barrier has been deactivated. From then on, the process can invoke \texttt{await} repeatedly without blocking, until a subsequent \texttt{trigger} increments the barrier phase and thereby activates the barrier again.

The \bfs\ method is called by \texttt{await} and by \texttt{register}. It blocks the calling process while the barrier is active in the local phase of that process. Accordingly, the loop condition at Line~\ref{line:simple_block_loop_start_2} compares $\var{sense}$ with the parity of $\var{myPhase}$, and not with the parity of the barrier phase. For a process that calls \bfs\ from \texttt{await}, the two coincide, since $\var{myPhase}=\var{phase}$ as explained above. For a process that calls it from \texttt{register}, $\var{myPhase}$ may equal $\var{phase}-1$. This happens if the barrier phase is advanced after the step in which the process became active. Since \texttt{trigger} is invoked only when the barrier is inactive, the transition to phase $\var{myPhase}$ has already been completed in this case, so the process should return and not block. The process is counted in the new transition, and it cooperates with it when it next invokes \texttt{await}.

While blocked, the process repeatedly reads the barrier state and checks whether $\var{remaining}$ is zero (Line~\ref{line:simple_block_detect_2}). If so, it attempts to deactivate the barrier by flipping $\var{sense}$ with a \textsc{CAS} (Line~\ref{line:simple_block_flip_sense_2}), which unblocks all blocked processes, including itself. The \textsc{CAS} succeeds only if the barrier is still active in phase $\var{myPhase}$, with $\var{remaining}=0$ and an unchanged $\var{size}$. In particular, a delayed process cannot deactivate the barrier in a later phase. If the \textsc{CAS} fails, the process evaluates the loop condition again.

The \texttt{trigger} method advances the barrier phase. Since $\var{sense}$ is left unchanged, the increment makes $\var{sense}$ differ from $\LSB(\var{phase})$, so the barrier becomes active and subsequent invocations of \texttt{await} block. Together with the phase advance, the current value of $\var{size}$ is copied into $\var{remaining}$. This snapshot is the number of active processes that must cooperate before the barrier can be deactivated. Because the entire barrier state is stored in a single machine word, both updates are performed atomically by one \textsc{CAS} (Line~\ref{line:help_trigger_cas_2}).

This \textsc{CAS} fails whenever a concurrent \texttt{register} or \texttt{leave} modifies $\var{size}$. If \texttt{trigger} simply retried, a sequence of such invocations could delay it forever. To make \texttt{trigger} wait-free, the phase advance is therefore performed with helping. The \texttt{trigger} method announces the transition by writing the new phase value to the auxiliary variable $\var{phaseTransition}$ (Line~\ref{line:simple_trigger_increment_phase_transition_2}), and then calls \texttt{helpTrigger}, which is also called by every \texttt{register}. The \texttt{helpTrigger} method reads $\var{phaseTransition}$ and the barrier state. As long as the announced phase is the successor of the barrier phase (Line~\ref{line:help_trigger_check_if_transition_complete_2}), it attempts the \textsc{CAS} described above and reads the barrier state again. A failed \textsc{CAS} means either that another process has completed the transition, in which case the loop terminates, or that $\var{size}$ has been modified, in which case the process retries with the updated value. Hence, when \texttt{helpTrigger} returns in \texttt{trigger}, the barrier phase equals the announced value. While a transition is pending, a process can modify $\var{size}$ at most twice, once by leaving and once by registering again, after which it executes \texttt{helpTrigger} and does not return from it before the phase is advanced. Thus, at most $2N$ modifications can interfere with the \textsc{CAS}, where $N$ is the number of processes, and \texttt{trigger} completes within a bounded number of its own steps.

After \texttt{helpTrigger} returns, \texttt{trigger} reads the barrier state once more (Line~\ref{line:simple_trigger_get_new_state_2}). If $\var{remaining}$ is zero (Line~\ref{line:simple_trigger_check_active_threads}), no further cooperation is required: either no process was active when the phase was advanced, or every process counted in the snapshot has already cooperated or left. In this case, \texttt{trigger} attempts to deactivate the barrier once (Line~\ref{line:simple_trigger_flip_sense}). A single attempt suffices. It can fail only if another process has already deactivated the barrier, or if a concurrent \texttt{register} has modified $\var{size}$. In the latter case, the registering process finds the barrier active in its local phase and deactivates it in \bfs.

The \texttt{register} method begins by incrementing $\var{size}$ with \FAA\ (Line~\ref{line:simple_register_increase_size_2}), which makes the calling process active. Since the entire barrier state is stored in a single machine word, the \FAA\ also returns the barrier phase at the exact instant at which the process becomes active, and the process stores this value in $\var{myPhase}$ (Line~\ref{line:simple_register_read_phase_2}). The process then calls \texttt{helpTrigger} (Line~\ref{line:simple_register_help_trigger_2}), so that a pending transition is completed before the process can modify $\var{size}$ again, as required for the wait-freedom of \texttt{trigger}. Finally, it calls \bfs\ (Line~\ref{line:simple_register_wait_2}). A process that registers while the barrier is active is not counted in $\var{remaining}$, and it blocks until the barrier is deactivated.

The \texttt{leave} method begins by decrementing $\var{size}$ with \FAA\ (Line~\ref{line:simple_leave_decrease_size}), which also returns the barrier phase. If this phase equals $\var{myPhase}$, the barrier is inactive, the process is not required to cooperate with any transition, and it becomes abstractly inactive at this step. Otherwise, the barrier is active, and the process was counted in $\var{remaining}$ when the phase was advanced but has not yet cooperated. The process therefore decrements $\var{remaining}$ as well (Line~\ref{line:simple_leave_decrease_remaining}). Until it does so, it is a departing process and remains abstractly active. Without this decrement, $\var{remaining}$ would never reach zero, and the barrier would never be deactivated.

Finally, the process reads the barrier state, and if $\var{remaining}$ is zero, it attempts to deactivate the barrier once. This matters when the last process required to cooperate leaves while no process is blocked in \bfs: the transition then completes immediately, and not only when some process later calls \bfs. As in \texttt{trigger}, a single attempt suffices.

The updates to \var{size} and \var{remaining} in \texttt{register},
\texttt{await}, and \texttt{leave} use \FAA, which completes in a
single step, whereas a CAS loop may be retried an unbounded number of
times under contention. Hence, \texttt{leave} is wait-free, and so is
\texttt{register} when the barrier is inactive and no \texttt{trigger}
is pending. CAS is used only where an update is conditional on the
current state: for the phase advance in \texttt{helpTrigger} and for
deactivation.

\paragraph{Handling overflow.}
Overflow may violate correctness because an update to one field may inadvertently modify an adjacent field. For example, incrementing \var{phase} may change \var{sense}, and incrementing \var{size} may change \var{remaining}. Accordingly, the implementation presented here supports at most $2^{16}-1$ simultaneously active processes and $2^{31}$ representable phase values. Exceeding the bound on the number of active processes may compromise correctness. In contrast, the bound on the number of abstract barrier phases can be removed by interpreting the stored \var{phase} value as a phase tag modulo $2^{31}$. In this case, the stored \var{phase} may differ from the abstract phase number: the abstract phase continues to increase monotonically, whereas its implementation-level representation wraps around to $0$ after reaching $2^{31}-1$. The algorithm does not rely on the ordering of stored phase values. It only tests phase tags for equality, checks whether one is the successor of another, and uses their parity, which keeps alternating across the wraparound because $2^{31}$ is even. Since the local phases of active processes differ by at most one, wraparound cannot cause two logically distinct relevant phases to be incorrectly identified as equal.

An implementation that permits phase wraparound must compute the successor phase tag modulo $2^{31}$ and write it into the \var{phase} field, instead of incrementing the whole word, so that changing the phase tag from $2^{31}-1$ to $0$ does not modify \var{sense}. The \var{phaseTransition} variable and the process-local phase values must likewise be interpreted modulo $2^{31}$, and the condition at Line~\ref{line:help_trigger_check_if_transition_complete_2} must use the modular successor relation. For simplicity, the pseudocode does not handle overflow explicitly.

The field widths chosen here are not essential. With wraparound
handled as described above, the same argument applies to a shorter
phase tag, and the bits it frees can be given to \var{size} and
\var{remaining}.

\section{Correctness Overview}\label{sec:correctness_overview}

This section explains informally why Algorithm~\ref{alg:simple_alg}
satisfies the properties of Section~\ref{sec:def:safety_progress}. It
is meant to convey the main ideas and is not a proof. A complete proof for the multi-word design appears in Appendix~\ref{sec:proof-correctness_aux}; the single-word design follows the same
structure and is simpler, because the phase advance and the snapshot
of $\var{size}$ occur in a single atomic step.

Fix an execution $E$ and a phase $p\ge 1$. Let $Q_p$ be the set of
processes counted in $\var{size}$ at the step that advances the phase
from $p-1$ to $p$. A process is considered active from its \FAA\ in
\texttt{register} until its last decrement in \texttt{leave}, as in
Section~\ref{sec:first_algorithm}. The argument rests on three
observations about $E(p)$, which are established together by
induction on the steps of $E$.

\emph{Activation.} The phase advances only through the CAS in
\texttt{helpTrigger}, which leaves $\var{sense}$ unchanged. Since
\texttt{trigger} is invoked only when the barrier is inactive, the
barrier is active at the beginning of $E(p)$. Every CAS that changes
$\var{sense}$ sets it to $\LSB(\var{phase})$ and succeeds only if
$\var{remaining}=0$. Hence, the barrier is deactivated at most once in
$E(p)$, and it then stays inactive until the next phase advance.

\emph{Counting.} While the barrier is active in $E(p)$,
$\var{remaining}$ is the number of processes in $Q_p$ that have not
yet decremented it. Each process in $Q_p$ decrements
$\var{remaining}$ at most once: in \texttt{await}, after observing
the active barrier, or in \texttt{leave}. In \texttt{leave}, the
\FAA\ on $\var{size}$ returns the phase atomically, so the process
decrements $\var{remaining}$ exactly if the barrier is active at that
step, in which case it belongs to $Q_p$. In particular, a departing
process, which has decremented $\var{size}$ but not yet
$\var{remaining}$, is still counted, and the barrier cannot be
deactivated before it completes its second decrement. A process that
registers after the advance is blocked while the barrier is active,
and therefore does not decrement $\var{remaining}$.

\emph{Local phases.} While the barrier is active in $E(p)$, an active
process has local phase $p-1$ if it belongs to $Q_p$ and has not yet
cooperated, and local phase $p$ otherwise. A process with local phase
$p$ is inside \texttt{await} or \texttt{register} and does not return
before deactivation. By the first two observations, deactivation
occurs only after every process in $Q_p$ has cooperated or left, so
while the barrier is inactive in $E(p)$, every active process has
local phase $p$. A registering process obtains the phase atomically
with becoming active, and therefore fits the same description.

\emph{Safety.} Suppose a process $q$ operates with local phase $p$.
Then either the barrier is inactive with phase $p$, and every active
process has local phase $p$, or the barrier is active with phase
$p+1$, and $q$ belongs to $Q_{p+1}$ and has not yet cooperated. In the
latter case, every other active process, including one that is
executing \texttt{register}, has local phase $p$ or $p+1$. A process
with local phase $p+1$ remains blocked until the barrier is
deactivated, which cannot happen before $q$ cooperates or leaves.
Thus, no process operates in phase $p+1$ while $q$ operates in phase
$p$.

\emph{Progress.} The \texttt{trigger} method is wait-free by the
helping argument of Section~\ref{sec:dynamic_barrier_methods_simple_alg}.
For completion, suppose that the barrier is active and
$\var{Remaining}=0$, that is, $\var{remaining}=0$. From this point on, no process
decrements $\var{remaining}$ or $\var{size}$, and the phase does not
advance, so the barrier state changes only when a process registers,
which each process does at most once before blocking. The step that
made $\var{remaining}$ zero belongs to an \texttt{await}, which
continues to \bfs, or to a \texttt{leave} or a \texttt{trigger}, which
attempts deactivation once; such an attempt can fail only because of
a concurrent \texttt{register}, whose process then enters \bfs. In an
admissible execution, either the single attempt succeeds, or some
process keeps taking steps in \bfs, and its CAS succeeds once no
further process registers.

\section{Evaluation}\label{sec:evaluation}

We implemented both designs in Java, using atomic variables for the
shared-memory primitives, and measured them with two microbenchmarks on
a dual-socket Intel Xeon Gold 6338 server with 64 physical cores,
running OpenJDK 21.0.10. The benchmarks characterize the overhead of
the abstraction: the cost of polling an inactive barrier, and the cost
of a synchronization. Appendix~\ref{sec:evaluation_full} describes the setup and methodology in detail.

\begin{figure}[t]
  \centering
  \includegraphics[width=\columnwidth]{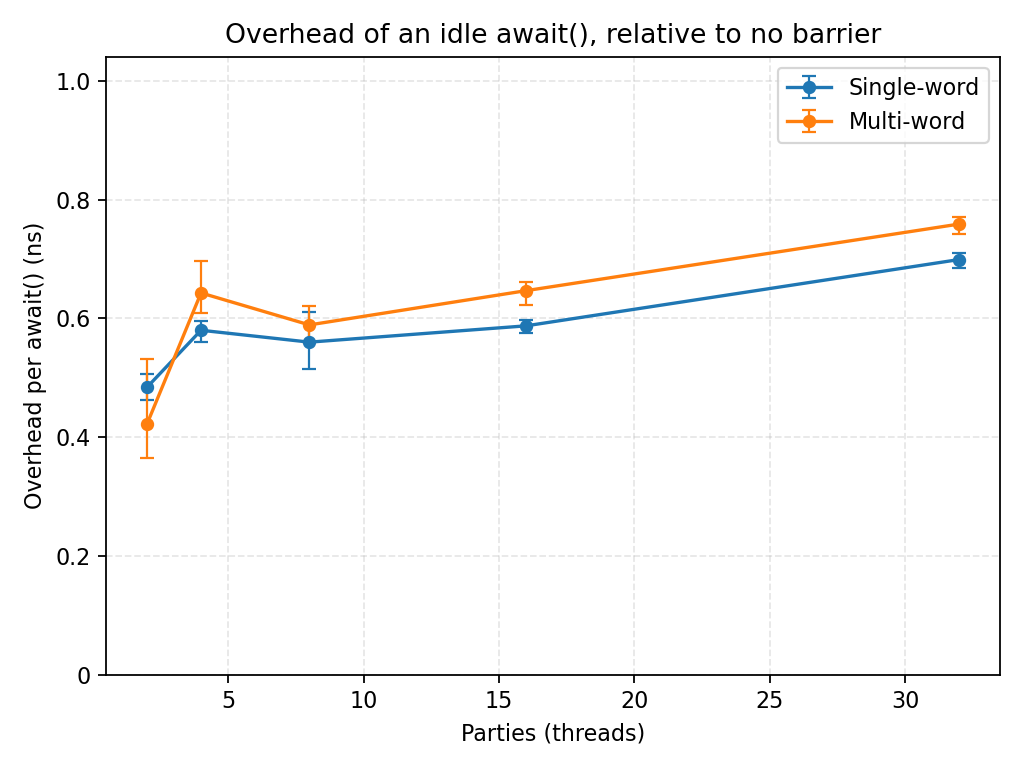}
  \caption{Idle-path overhead relative to omitting the barrier check.
  Markers show the mean across three array sizes, and bars show their range.}
  \label{fig:idle-await-cost}
  \Description{Idle-path overhead of the single-word and multi-word
  implementations for 2 to 32 threads.}
\end{figure}

\paragraph{Idle-path overhead.}
In the intended usage, processes poll by invoking \texttt{await}, and
the barrier is almost always inactive; \texttt{await} then reads the
barrier state once and returns. To measure this cost, each thread
repeatedly invokes \texttt{await} and then performs about 100\,ns of
private computation, and we compare against the same loop without the
call. Figure~\ref{fig:idle-await-cost} shows the difference for 2 to 32
threads: an idle \texttt{await} adds about 0.6\,ns per call on average,
and between 0.4 and 0.8\,ns at every thread count. The two designs
differ by at most about 0.06\,ns, with no consistent sign, as expected,
since both only read shared state on this path.

\paragraph{Cost of a synchronization.}
To put the cost of a phase transition in context, we used each design
to emulate a static barrier (the reduction appears in Appendix~\ref{sec:reduction_standard_barrier})
and compared it with \texttt{CyclicBarrier}~\cite{javaBarrier} and
\texttt{Phaser}~\cite{javaPhaser} from \texttt{java.util.concurrent},
for 2 to 64 threads. Each measurement is the mean over 500{,}000
synchronization rounds, following 10{,}000 warm-up rounds. The time per
synchronization of our two designs was between 0.7 and 1.8 times that
of \texttt{Phaser}, and exceeded it mainly at two threads. It was at
least four times lower than that of \texttt{CyclicBarrier}, which
blocks waiting threads through a lock, whereas our implementations
spin. The emulation adds a coordination stage that the intended usage
does not need.

\section{Related Work}
\label{sec:barriers-background}

Traditional implementations of barrier synchronization assume that the set of cooperating processes is statically predetermined. A classic implementation of the static barrier is the \textsl{centralized sense-reversing barrier}~\cite{hensgen1988two,10.1145/103727.103729}, in which processes keep count of how many have reached the barrier. Once all processes have arrived, a {\em sense} flag is reversed to signal that the current phase transition has completed. 

Some functionality extensions proposed for static barriers include the \textsl{fuzzy barrier}~\cite{10.1145/68182.68187}, which allows processes to distinguish between code regions that require synchronization and code regions that do not. A process can execute non-synchronized code while it is logically blocked at the barrier.
Another capability enhancement is the \textsl{two-phase barrier}~\cite{article_two_phase_barrier}, which allows processes to begin executing Phase $p$ only after all processes have completed execution of Phase $p-2$. 


A widespread implementation of a dynamic barrier (with no idle time) is provided in Java~\cite{javaPhaser}, building on ideas presented in \cite{10.1145/1375527.1375568}.

Many optimizations have been proposed to reduce contention, initially in the context of static barriers~\cite{10.1007/BF02577741, 10.1145/103727.103729, 10.1145/106972.106999, Cheng2004AnO}, and later extended to dynamic barriers as well~\cite{c++csp2}. An interesting question for future work is to apply all these techniques to dynamic barriers with idle time.

In~\cite{10.1007/978-3-642-17679-1_13}, the authors formally define dynamic barriers, extending the static definitions in \cite{MISRA1991101}, and propose an implementation satisfying the proposed properties. Their definition and implementation cannot be straightforwardly extended to a barrier with idle time, because newly registering processes wait until the next phase before they begin operating. Such a wait is unbounded when idle time is allowed. 


Clocks~\cite{10.1145/1103845.1094852, 10.1007/11539452_28} and their extension to phasers~\cite{10.1145/1375527.1375568}
support dynamic registration and arrival-driven phase synchronization.
They also provide signal-only operations that allow a process to notify
other participants without blocking. Their phase transitions are
nevertheless driven by participant signaling. In contrast, the dynamic
barrier with idle time remains inactive until an explicit
\texttt{trigger} invocation requests a transition, and an
\texttt{await} invocation during an idle period returns without
contributing to a future phase transition.

Bounded-phase-skew phasers~\cite{inproceedings_k_phaser} address a different extension:
they permit processes to execute concurrently in nearby phases. The
dynamic barrier with idle time instead requires all operating processes
to cross a common phase boundary before the system enters the next idle
period.

Gammie et al.~\cite{10.1145/2737924.2738006} provide a machine-checked
safety proof of an on-the-fly garbage collector under x86-TSO,
including the soft handshakes through which the collector communicates
phase changes to application threads. Their handshakes are ragged:
threads that have not yet responded keep running alongside threads
that have, and thread creation and termination are not modeled. In
contrast, our abstraction brings all participants across a common
phase boundary under dynamic membership, and it is specified, with
safety and progress properties, independently of any particular
collection algorithm.

\section{Conclusion}
\label{sec:conclusion}

In this paper, we introduced the \emph{dynamic barrier with idle time}, a synchronization abstraction that formalizes the synchronization pattern underlying GC safepoint polling. It extends dynamic barriers with explicitly triggered phase transitions and support for idle periods. The abstraction applies to settings in which synchronization is required only occasionally, but where the set of participating processes may change both between and during phase transitions. 
We formalized the dynamic barrier with idle time and defined safety and progress properties that capture its intended behavior. We then presented a single-word implementation of the abstraction and outlined its correctness; a multi-word implementation and a complete proof of its correctness appear in Appendices~\ref{sec:impl} and~\ref{sec:proof-correctness_aux}. Our microbenchmarks suggest that the additional functionality required to support explicitly triggered phase transitions and idle periods introduces only modest overhead when the barrier is used for regular synchronization. They also indicate that periodically polling an inactive barrier, as expected in the intended usage model, incurs very little additional cost. Integrating the barrier into a production runtime is an interesting direction for future work.


\begin{acks}
This work was supported by the
\grantsponsor{ISF}{Israel Science Foundation (ISF)}{}
under Grant No.~\grantnum{ISF}{3673/25}.

The authors used AI-based tools for copy-editing and
improving the presentation of this paper. The authors
reviewed all content and take full responsibility for it.
\end{acks}

\bibliographystyle{ACM-Reference-Format}
\bibliography{sample-base}

\clearpage

\appendix

\section{A Multi-Word State Design}  \label{sec:impl}

In this appendix, we generalize the implementation beyond a single machine word because fitting all parameters into one word imposes restrictive bounds in some applications.

One possible approach relies on the availability of double-width atomic operations, which are supported on many architectures and programming environments. In this setting, the barrier state can be split across two adjacent machine words: one storing the \var{phase} and \var{sense}, and the other storing \var{size} and \var{remaining}. This layout easily increases the supported number of processes to $2^{32}-1$ and the number of phases to $2^{63}$. However, support for wide atomic operations is not universally available across architectures, and is sometimes restricted by the programming environment.

Therefore, we present a multi-word design that distributes the barrier state across three machine words and does not rely on double-width atomic operations. The design supports up to $2^{62}-1$ simultaneously active processes and $2^{63}$ phases, and implements the dynamic barrier with idle time defined in Section~\ref{sec:dynamic-barrier}.

\subsection{The Barrier State}

The following global fields are maintained as properties of the barrier:
\begin{itemize}
    \item \var{phase}: The current barrier phase, initialized to $0$.
    \item \var{sense}: The barrier's sense bit, following traditional implementations of static barriers~\cite{10.1145/103727.103729}. The barrier is active if and only if the least significant bit (\emph{LSB}) of the phase number differs from \var{sense}. The \var{sense} is initialized to $0$.
    \item \var{size}: The current number of active processes, initialized to $0$.
    \item \var{remaining}: The number of active processes at the last execution of \texttt{trigger}. This value is decremented each time such a process notifies that it is ready to move to the next phase or leaves. Once it reaches $0$, the barrier can be deactivated for that phase. It is initialized to $0$.
    \item \var{phMod4}: A specialized two-bit counter incremented (modulo $4$) on each phase advance. It is used in \texttt{trigger}, \texttt{register}, and \texttt{leave} to coordinate the $\var{phase}$ increment with the snapshot of $\var{size}$ stored in $\var{remaining}$. \var{phMod4} resides in the two most significant bits of the word that contains \var{size}. It is initialized to $0$. (An explanation of this flag is provided later, in the description of the \texttt{register} method.)
\end{itemize}

In addition to the global state, each process stores a local phase number as process-local data under the name $\var{myPhase}$.

The correspondence between the implementation variables and the abstract barrier state is as follows. Let $\var{departing}$ denote the number of processes executing \texttt{leave} that have decremented the implementation-level $\var{size}$ at Line~\ref{line:leave_decrease_size_2}, are required to decrement $\var{remaining}$ at Line~\ref{line:leave_decrement_remaining_2}, and have not yet performed that decrement. Such processes remain abstractly active until they decrement $\var{remaining}$. Therefore, the abstract barrier size is $\var{Size}=\var{size}+\var{departing}$. The variable \var{phase} directly represents the abstract $\var{Phase}$. The abstract $\var{Active}$ value is true exactly when $\var{sense}\neq\LSB(\var{phase})$. Each process stores its abstract $\var{LocalPhase}$ in the process-local variable \var{myPhase}. Finally, the abstract $\var{Remaining}$ equals $\var{remaining}$ while the barrier is active, and is $0$ otherwise. A process that increments $\var{size}$ after the snapshot of $\var{size}$ is taken, but before the barrier phase is incremented, is executing \texttt{register} when the barrier becomes active. In accordance with the definition of $\var{Remaining}$, it is not counted, and it remains blocked until the barrier is deactivated.

The additional \var{phMod4} variable represents the two least significant bits of the phase. It is modified atomically with the recording of the \var{size} field. Its purpose is to identify, modulo~4, the $\var{phase}$ associated with the $\var{size}$ snapshot. 

\begin{figure}[h]
  \centering
  \includegraphics[width=\columnwidth]{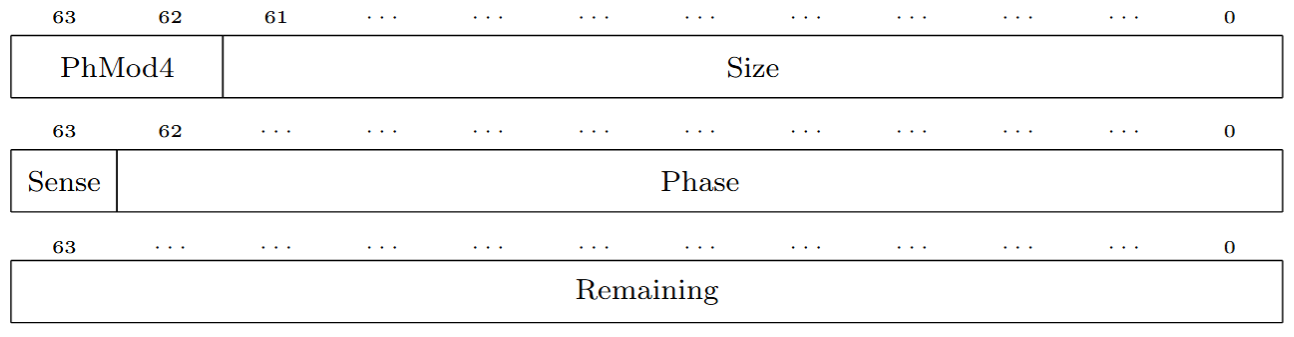}
  \caption{Bit layout of the shared state in the multi-word design.}
  \label{fig:word.layout}
  \Description{A picture that shows the layout of the dynamic barrier with idle time variables.}
\end{figure}

We pack the values of \var{size} and \var{phMod4} into a single 64-bit word so they can be updated atomically. The two most significant bits (MSBs) store \var{phMod4}, and the remaining 62 least significant bits (LSBs) store \var{size}. Similarly, \var{sense} and \var{phase} are stored together in a separate 64-bit word: the most significant bit stores \var{sense}, and the remaining 63 LSBs store \var{phase}. Packing them together lets us read both fields atomically and decide whether the barrier is active when \var{phase} is read. Figure~\ref{fig:word.layout} illustrates the bit layout.

We note that overflows of any field other than $\var{phMod4}$ may break correctness, since an update to one field can change others (e.g., incrementing \var{phase} changes \var{sense}, or incrementing \var{size} changes \var{phMod4}). For this reason, the implementation shown here limits the barrier to at most $2^{63}$ distinct phases and at most $2^{62}-1$ simultaneously active processes.

For the $\var{phMod4}$ field, we exploit the fact that it is stored in the two most significant bits of the variable that also contains $\var{size}$. As a result, after every four increments, these bits wrap around to 0. This allows us to efficiently implement addition modulo~4 on the $\var{phMod4}$ field.

A process that invokes the \texttt{trigger} method increments the barrier phase and activates the barrier. After a preparatory decrement of $\var{remaining}$, which is explained in Section~\ref{sec:dynamic_barrier_methods}, the method increments \var{phMod4} and, in the same atomic step, reads the value of \var{size}. This value is then added to $\var{remaining}$ in a separate step, and finally the barrier $\var{phase}$ is incremented. Let $Q$ denote the set of active processes reflected in \var{size} at the step that increments \var{phMod4}. As in the single-word design, all processes in $Q$ must cooperate before the barrier can become inactive.

Accordingly, \texttt{register} and \texttt{leave}, the only methods that modify $\var{size}$, read the value of $\var{phMod4}$ in the same step, and use it to determine whether the process belongs to $Q$. A registering process that modifies $\var{size}$ before the increment of $\var{phMod4}$ but observes the new barrier phase belongs to $Q$, and it decrements \var{remaining} before blocking. A registering process that observes the new value of \var{phMod4} does not belong to $Q$; it does not modify \var{remaining} and is blocked until the barrier is deactivated. A leaving process that observes a value of \var{phMod4} that differs from its local phase belongs to $Q$ and has not yet cooperated, so it decrements \var{remaining}.

The deactivation mechanism of the barrier is identical to that of the single-word implementation. Once the barrier phase is incremented, the barrier becomes active in the new phase. When \var{remaining} reaches zero, processes use the CAS at Line~\ref{line:block_flip_sense_2} to set the $\var{sense}$ bit to $\LSB(\var{phase})$. At that point, processes are free to proceed until the phase is incremented again.

\begin{figure}[h]
  \centering
  \includegraphics[scale=0.35]{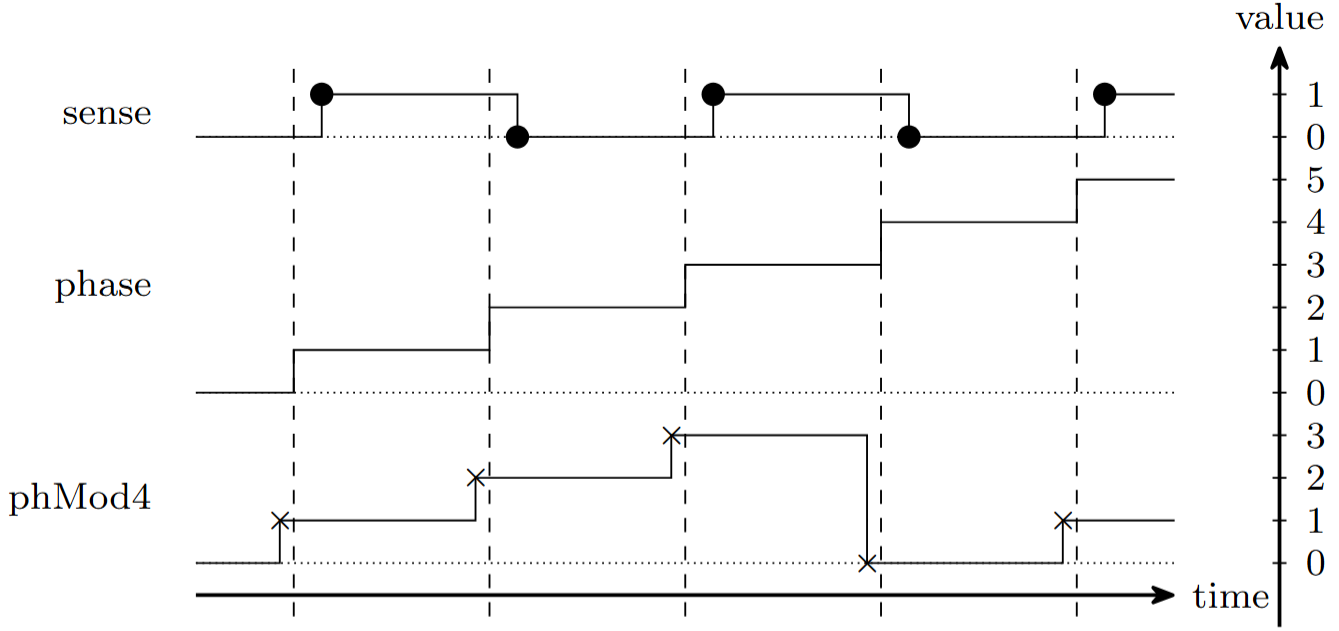}
  \caption{Vertical lines indicate steps where \var{phase} is incremented. Black bullets indicate steps where \var{sense} is flipped. The barrier is inactive when \var{sense} equals the LSB of \var{phase}, and active otherwise. Small crosses indicate steps where \var{phMod4} is incremented, just before \var{phase} is incremented.}
  \label{fig:sense-phase}
  \Description{A diagram that shows the values of the \emph{phase} and \emph{sense} variables in an execution.}
\end{figure}

The evolution of the state is depicted in Figure~\ref{fig:sense-phase}, which shows how the values of \var{sense}, \var{phase}, and \var{phMod4} change over an execution.

\begin{algorithm*} 
\caption{Multi-word implementation} \label{alg:main_alg_2}
\begin{flushleft} 
\begin{minipage}{\textwidth} 
\begin{algorithmic} [1]

\PROCEDURE{blockUntilInactive} \label{alg:block_function}
\item []\COMMENT{Helper function that blocks and checks if the barrier needs to become inactive}
\WHILE [Block while barrier is active] {$\LSB(\var{myPhase}) \neq \var{sense}$} \label{line:block_loop_start_2}

    \IF [Check if all active processes during the increment to $\var{phMod4}$ have cooperated] {$\var{remaining} == 0$} \label{line:block_detect_2}
    \item [] \COMMENT{Attempt to flip the $\var{sense}$, thereby deactivating the barrier.}
        \STATE $\textsc{CAS}(\langle \var{sense}, \var{phase} \rangle, \langle !\LSB(\var{myPhase}), \var{myPhase} \rangle, $ $\langle \LSB(\var{myPhase}), \var{myPhase} \rangle)$ \label{line:block_flip_sense_2}
\ENDIF
\ENDWHILE \label{line:block_loop_end_2}
\ENDPROCEDURE

\PROCEDUREREQ{await}{Process must be active} \label{alg:await_2}
\IF [Check if the barrier is inactive] {$\var{sense} == \LSB(\var{phase})$} \label{line:await_check_barrier_phase_2}
    \RETURN \COMMENT{If it is inactive, return}
\ENDIF
\STATE $\var{myPhase} \gets \var{myPhase} + 1$ \label{line:await_increment_local_phase_2}\COMMENT{Otherwise, advance the process's local phase by one}
\STATE $\FAA(\var{remaining}, -1)$ \COMMENT{Record that this process has cooperated in phase $\var{myPhase}$} \label{line:await_decrease_remaining_2}
\STATE $\var{blockUntilInactive}()$ \COMMENT{Wait until the barrier is inactive in phase $\var{myPhase}$} \label{line:await_wait_2}
\ENDPROCEDURE

\PROCEDUREREQ{leave}{Process must be active} \label{alg:leave_2}
\STATE \label{line:leave_decrease_size_2} $\langle \var{tempPhMod4}, \var{tempSize} \rangle \gets \FAA(\langle \var{phMod4}, \var{size}\rangle,\langle 0, -1\rangle) $\label{line:leave_decrease_size} 
\IF [If the process was active at the last trigger] {$\var{tempPhMod4} \neq \var{myPhase} \pmod 4$}  \label{line:leave_check_parity_2}
\STATE $\FAA(\var{remaining}, -1)$ \COMMENT{Decrement $\var{remaining}$ so that it does not block other processes} \label{line:leave_decrement_remaining_2}
\ENDIF

\ENDPROCEDURE

\PROCEDURE{trigger} \label{alg:trigger_2}
\STATE $\textsc{FetchAndAdd}(\var{remaining}, - 1)$ \COMMENT{Prevent premature deactivation before $\var{remaining}$ is initialized} \label{line:trigger_decrement_remaining_2}


\STATE $\langle \var{tempMod}, \var{tempSize} \rangle \gets \FAA(\langle \var{phMod4}, \var{size} \rangle,\;\langle 1, 0 \rangle)$ \COMMENT{Increment $\var{phMod4}$ and read $\var{size}$} \label{line:trigger_increment_phmod4_2}

\STATE $\FAA(\var{remaining}, \var{tempSize} + 1)$ \COMMENT{Add the recorded number of active processes and offset the earlier decrement} \label{line:trigger_set_remaining_2}
\STATE $\langle \var{tempSense}, \var{tempPhase} \rangle \gets \FAA(\langle \var{sense}, \var{phase} \rangle, \langle 0, 1 \rangle)$  
\label{line:trigger_increase_phase_2}\COMMENT{Increment phase}
\IF [Check if all active processes during the increment to $\var{phMod4}$ have cooperated] {$\var{remaining} == 0$} \label{line:trigger_check_active_threads_2}
\STATE $\textsc{CAS}( \langle \var{sense}, \var{phase} \rangle, \langle !\LSB(\var{tempPhase}+1), \var{tempPhase}+1 \rangle, \langle \LSB(\var{tempPhase}+1), \var{tempPhase}+1 \rangle)$ \label{line:trigger_flip_sense_2}\COMMENT{Attempt to flip the sense}
\ENDIF
\ENDPROCEDURE

\PROCEDUREREQ{register}{Process must be inactive} \label{alg:register_2} 

\STATE \label{step:activation:register}
$\langle \var{tempMod}, \var{tempSize} \rangle \gets \FAA(\langle \var{phMod4}, \var{size}\rangle,\langle 0, 1\rangle) $  \label{line:register_increase_size_2} 
\STATE $\var{myPhase} \gets  \var{phase}$ \label{line:register_read_phase_2} \COMMENT{Assign the barrier phase to the process}

\IF {$\var{tempMod} = \var{myPhase} - 1 \pmod 4$} \label{line:register_check_parity_smaller_2}
\STATE $\FAA(\var{remaining}, -1)$  \COMMENT{Record that this process has cooperated in phase $\var{myPhase}$}\label{line:register_decrement_remaining_2}
\ENDIF
\IF {$\var{tempMod} = \var{myPhase} + 1 \pmod 4$} \label{line:register_check_parity_bigger_2}
\STATE $\var{myPhase} \gets \var{myPhase} + 1$ \COMMENT{Advance the process's local phase by one} \label{line:register_increment_phase_2}
\ENDIF

\item [] \COMMENT{Either $\var{phMod4}$ now matches $\var{myPhase}$ or the process announced itself blocked} 
\STATE $\var{blockUntilInactive}()$ \COMMENT{Wait until the barrier is inactive for phase: $\var{myPhase}$} \label{line:register_wait_2}
\ENDPROCEDURE

\end{algorithmic}
\end{minipage}
\end{flushleft}
\end{algorithm*}

\subsection{The Barrier Methods} \label{sec:dynamic_barrier_methods}

We now describe how the barrier operations are implemented in the multi-word design. The code for all methods appears in Algorithm~\ref{alg:main_alg_2}.

The \texttt{await} method returns immediately if the barrier is inactive. Otherwise, it cooperates with the ongoing transition and blocks until the barrier is deactivated. It starts by reading the barrier $\var{phase}$ and $\var{sense}$ and checking whether $\LSB(\var{phase})\neq \var{sense}$ (Line~\ref{line:await_check_barrier_phase_2}). If the two are equal, the barrier is inactive and the method returns. Otherwise, the process increments $\var{myPhase}$ (Line~\ref{line:await_increment_local_phase_2}). This makes $\var{myPhase}$ equal to the barrier phase, because the local phase of a process that invokes \texttt{await} lags behind the barrier phase by at most one, as shown in Appendix~\sref{sec:proof-correctness_aux}. The process then announces its cooperation by decrementing $\var{remaining}$ (Line~\ref{line:await_decrease_remaining_2}) and calls \bfs\ (Line~\ref{line:await_wait_2}), which returns once the barrier has been deactivated. From then on, the process can invoke \texttt{await} repeatedly without blocking, until a subsequent \texttt{trigger} increments the barrier phase and thereby activates the barrier again.

We highlight a periodic pattern in the behavior of the barrier and the active processes (formalized in Section~\sref{sec:proof-correctness_aux}). Before the barrier phase is incremented, all active processes have $\var{myPhase}$ equal to the global $\var{phase}$, and $\var{sense}$ satisfies $\LSB(\,\var{phase}\,)=\var{sense}$. At this stage, \texttt{await} does not block, because the equality causes an immediate return at the beginning of \texttt{await}. Next, executing \texttt{trigger} increments $\var{phase}$, yielding $\var{sense} \neq \LSB(\,\var{phase}\,)$. At this stage, any process executing \texttt{await} reaches Line~\ref{line:await_increment_local_phase_2} and updates $\var{myPhase}$ to match $\var{phase}$, then decrements $\var{remaining}$ to indicate it is waiting for deactivation, and finally calls \bfs\ (Line~\ref{line:await_wait_2}).

The \bfs\ method is called by \texttt{await} and by \texttt{register}. It blocks the calling process until the barrier is inactive in the local phase of that process. Accordingly, the loop condition at Line~\ref{line:block_loop_start_2} compares $\var{sense}$ with the parity of $\var{myPhase}$, and not with the parity of the barrier phase. If a process invokes this function from \texttt{await}, as explained above it enters with its local phase equal to the barrier phase. If it invokes the function from \texttt{register}, we later prove that its local phase may differ from the barrier phase by $1$.

If $\var{myPhase} = \var{phase} - 1$, the barrier must already be deactivated in phase $\var{myPhase}$, so the process should not block; evaluating the condition with the process’s local phase achieves this. If $\var{myPhase} = \var{phase} + 1$, a \texttt{trigger} execution is in progress, but the barrier phase has not yet been incremented to $\var{myPhase}$. Thus, the barrier is already deactivated in Phase $\var{phase}$, and evaluating the condition against $\var{myPhase}$ correctly blocks the process and prevents a safety violation (since other processes may still be operating with local phase equal to $\var{phase}$).

While blocked, the process repeatedly checks whether $\var{remaining}$ is zero (Line~\ref{line:block_detect_2}). If so, it attempts to deactivate the barrier by flipping $\var{sense}$ with a \textsc{CAS} (Line~\ref{line:block_flip_sense_2}), which unblocks all blocked processes, including itself. The \textsc{CAS} succeeds only if the barrier is still active in phase $\var{myPhase}$, so a delayed process cannot deactivate the barrier in a later phase.

The \texttt{leave} method begins by decrementing $\var{size}$ (Line~\ref{line:leave_decrease_size}). The $\var{phMod4}$ bits read during this decrement are then compared with the two least significant bits of the process's local phase (Line~\ref{line:leave_check_parity_2}). If they differ, a \texttt{trigger} execution has begun since the process last updated its local phase. In this case, the process was counted in the snapshot stored in $\var{remaining}$ and has not yet cooperated, so it must decrement $\var{remaining}$ as well (Line~\ref{line:leave_decrement_remaining_2}). Until it does so, it is a departing process and remains abstractly active. Without this decrement, $\var{remaining}$ would never reach zero, and the barrier would never be deactivated. Otherwise, the process becomes abstractly inactive when it decrements $\var{size}$. (We elaborate on the $\var{phMod4}$ bits when explaining \texttt{register} below.)

We note that, unlike in the single-word implementation, \texttt{leave} does not itself attempt to deactivate the barrier when its decrement causes \var{remaining} to become $0$. This does not violate the progress guarantee. Once \var{remaining} reaches $0$, any process that subsequently executes \texttt{await} or \texttt{register} reaches \bfs, where it detects that all required processes have cooperated and attempts to deactivate the barrier. Moreover, in an admissible execution, barrier-method steps continue to occur, and they cannot consist indefinitely only of \texttt{leave} operations, since each such operation reduces the number of active processes. Therefore, some process eventually reaches \bfs\ and performs the required deactivation. Avoiding this additional work in \texttt{leave} keeps the operation short and wait-free.

The \texttt{trigger} method advances the barrier phase, which immediately causes active processes that invoke \texttt{await} to block, because $\var{sense}$ then differs from $\LSB(\var{phase})$. Before incrementing $\var{phase}$, \texttt{trigger} increments $\var{phMod4}$ by one (modulo $4$), reading $\var{size}$ in the same atomic step, and then adds the value read to $\var{remaining}$. This records how many processes must cooperate before the barrier can be deactivated. Because $\var{phMod4}$ and $\var{size}$ share the same memory word, \texttt{trigger} performs the $\var{phMod4}$ increment with a \FAA, thereby reading $\var{size}$ and incrementing $\var{phMod4}$ atomically (Line~\ref{line:trigger_increment_phmod4_2}). We later show that between the deactivation of one phase and the next increment of $\var{phMod4}$, $\var{remaining}$ does not change. Since \texttt{trigger} may be invoked only when the barrier is inactive, $\var{remaining}=0$ at invocation time, as proved below. Therefore, before incrementing $\var{phMod4}$, we decrement $\var{remaining}$ once (Line~\ref{line:trigger_decrement_remaining_2}). Because other processes only decrement $\var{remaining}$, this pre-decrement prevents newly registering processes that observe the new $\var{phMod4}$ value from seeing $\var{remaining}=0$ before the recorded $\var{size}$ is added.

Next, \texttt{trigger} advances the barrier phase from $p$ to $p+1$ (Line~\ref{line:trigger_increase_phase_2}). A corner case arises when $\var{remaining}=0$ after the recorded
participant count has been added. In this case (Line~\ref{line:trigger_check_active_threads_2}), the process executing \texttt{trigger} attempts to deactivate the barrier using the CAS at Line~\ref{line:trigger_flip_sense_2}. If the CAS succeeds, it sets $\var{sense}$ to $\LSB(p+1)$ and deactivates the barrier. If it fails, then another process has already modified the $\langle \var{sense},\var{phase}\rangle$ word. Since no other \texttt{trigger} operation executes while the barrier is active, the phase cannot have advanced again. Therefore, the failed CAS implies that another process has already deactivated the barrier. In either case, subsequent registering processes are free to operate in phase $p+1$, and no active process has a smaller local phase. Note that \texttt{trigger} contains no loop and completes in a constant number of its own steps. Hence, it is wait-free, and the helping mechanism of the single-word design is not needed.

The \texttt{register} method starts by incrementing $\var{size}$ (Line~\ref{line:register_increase_size_2}), which makes the current process active. Next, it reads the barrier phase and assigns it to the process's local phase (Line~\ref{line:register_read_phase_2}). At this point, the $\var{phMod4}$ bits become crucial. Newly registering processes should not interfere with deactivation for the current phase. Thus, if a process increments $\var{size}$ after a snapshot of $\var{size}$ was recorded in $\var{remaining}$, equivalently, after $\var{phMod4}$ was incremented in the \texttt{trigger} that advances the barrier phase from $p$ to $p{+}1$, the process is treated as having registered in $E(p{+}1)$. Because $\var{remaining}$ records $\var{size}$ when $\var{phMod4}$ is incremented, this process's activity is not represented in $\var{remaining}$, and it should not decrement it. Therefore, if $\var{phMod4}$ matches the two least significant bits of the process's local phase, the process simply executes \bfs\ (Line~\ref{line:register_wait_2}), which keeps it blocked until the barrier deactivates.

Let us now discuss what happens when $\var{phMod4}$ does not match the two least significant bits of the process’s assigned local phase. As shown in Section~\sref{sec:proof-correctness_aux}, $\var{phMod4}$ and $\var{myPhase}$ differ by at most one modulo~4. If $\var{phMod4} \equiv_4 \var{myPhase} - 1 $, the registering process increments $\var{size}$, and before it reads $\var{phase}$, a concurrent \texttt{trigger} increments $\var{phMod4}$ and $\var{phase}$, recording $\var{size}$. Because $\var{remaining}$ is set to the recorded $\var{size}$ before $\var{phase}$ is incremented (Line~\ref{line:trigger_set_remaining_2}), and because the registering process incremented $\var{size}$ before that record, it must cooperate by decrementing $\var{remaining}$ before calling \bfs\  (Lines~\ref{line:register_check_parity_smaller_2}--\ref{line:register_decrement_remaining_2}).

If $\var{phMod4} \equiv_4 \var{myPhase} + 1 $, the registering process increments $\var{size}$ after $\var{phMod4}$ is incremented but reads $\var{phase}$ before \texttt{trigger} increments it. Consequently, the process is not represented in the recorded $\var{size}$ and must not decrement $\var{remaining}$, to avoid premature deactivation while some process with a smaller local phase has not yet invoked \texttt{await}. Instead, it is considered as if registering in $E(p+1)$, and it increments its local phase once and then calls \bfs\ (Lines~\ref{line:register_check_parity_bigger_2}--\ref{line:register_increment_phase_2}).

\section{Correctness and Progress}\label{sec:proof-correctness_aux}
In this appendix, we prove that the multi-word design from Appendix~\ref{sec:impl} satisfies the safety and progress properties.
We begin with basic claims that establish properties and invariants of executions of the dynamic barrier with idle time.
We first fix terminology by defining the execution steps referenced in the proofs.

\paragraph{Phase change.}
Fix an execution $E$ and a barrier phase value $p$.
The {\tt trigger} method increments the barrier phase; just before doing so, it atomically records $\var{size}$ and increments $\var{phMod4}$ (modulo~4) by $1$.
Let $C$ be a configuration in $E$ with $\var{phase}=p-1$ such that the next step from $C$ is taken by a process executing {\tt trigger} that performs the \FAA\ operation at Line~\ref{line:trigger_increment_phmod4_2}. That step atomically records $\var{size}$ and increments $\var{phMod4}$.
For each execution $E$ and each $p\in\mathbb{N}$, let $t_{\var{init}}(E,p)$ denote the index of this step.
If the barrier is never advanced to phase $p$ in $E$, define $t_{\var{init}}(E,p)=\infty$.
By inspecting the code of {\tt trigger}, $t_{\var{init}}(E,p)$ always precedes the first configuration in $E(p)$, since this step occurs before the increment of $\var{phase}$ at Line~\mref{line:trigger_increase_phase_2}.
For the special case $p=0$, define $t_{\var{init}}(E,0)=0$.

\paragraph{Detecting the need to deactivate.}
Next, we define the step at which some process determines that all active processes have decremented $\var{remaining}$ and the barrier can be deactivated.
In Claim~\ref{claim:sense_flip_once} we prove that within $E(p)$ there is at most one step in which a process flips $\var{sense}$.
A process may flip $\var{sense}$ only after evaluating $\var{remaining}=0$ in \bfs\  or in {\tt trigger}.
If $\var{sense}$ is flipped in $E(p)$ by process $q$, define $t_{\var{detect}}(E,p)$ to be the index of the step in which $q$ evaluates one of these conditions to be true while the barrier phase is $p$, and define $t_{\var{flip}}(E,p)$ to be the index of the step in which $q$ flips $\var{sense}$ while the barrier phase is $p$.
Otherwise, set $t_{\var{detect}}(E,p)=\infty$ and $t_{\var{flip}}(E,p)=\infty$.

\paragraph{Deactivation point.}
Recall that the deactivation point for phase $p$ is the step in which the barrier’s $\var{Active}$ flag becomes \emph{false} while the barrier phase is $p$.
In our implementation, this occurs when $\var{sense}$ is set to match $\LSB(\var{phase})$.
Therefore, for every execution $E$, if $t_{\var{flip}}(E,p)<\infty$, then $t_{\var{flip}}(E,p)$ is the deactivation step of Phase $p$.

The above notation will be used throughout the proofs.
Fix $E$ and $p$. We will later establish the following recurring pattern for each segment $E(p)$. When the barrier phase is incremented from $p-1$ to $p$, the barrier immediately becomes active and remains active until $\var{sense}$ is flipped, at which point it becomes inactive. This flip either occurs exactly once in $E(p)$, or the barrier remains active for the remainder of the execution while in phase $p$.
Consequently, if $\var{sense}$ is flipped in $E(p)$, exactly one process flips it in exactly one step. Hence, $t_{\var{detect}}(E,p)$ and $t_{\var{flip}}(E,p)$ are well defined.
Moreover, by the precondition of {\tt trigger}, it is invoked at most once in $E(p-1)$ and only after the deactivation step of phase $p-1$. Thus, $t_{\var{init}}(E,p)$ is well defined.
It is also immediate from the definitions that, whenever finite,
\[
t_{\var{init}}(E,p)\ \le\ t_{\var{detect}}(E,p)\ \le\ t_{\var{flip}}(E,p).
\]

In the algorithm we compare $\var{phMod4}$ with the processes’ local phases using modulo-4 arithmetic.
In the proofs, we use either $\pmod{4}$ or $\equiv_4$ to indicate modulo-4 arithmetic.

\subsection{Invariants and properties} \label{sec:claims}

In this subsection we lay the foundations for the safety and progress proofs by establishing invariants on the barrier’s behavior in any execution.

We first map the implementation state to the abstract state. The abstract barrier $\var{Phase}$ and each process’s local phase are stored directly in $\var{phase}$ and $\var{myPhase}$, respectively. We compute the abstract $\var{Active}$ flag from $\var{sense}$ via
$\var{Active} = \var{True} \iff \LSB(\var{phase}) \neq \var{sense}$.

We do not store the set of active processes or, per phase, the set of processes that have notified the barrier. Instead, $\var{size}$ counts the number of active processes, and we treat $\var{Remaining}$ as follows. Processes that become active after \conf{init}{p} and before \conf{init}{p+1} are regarded as registered with local phase $p$. If the barrier is still active, they are not counted in $\var{remaining}$. If they register before \conf{init}{p}, they are already active and cooperate by decrementing $\var{remaining}$ in {\tt await} or {\tt register}. When $\var{remaining}$ reaches $0$, we regard this as all active processes having indicated readiness to advance, and processes attempt to deactivate the barrier. We use $\var{phMod4}$ to distinguish when processes become active; Claim~\ref{claim:parity} establishes the connection between the $\var{phMod4}$ bits and the barrier phase value.

We first observe that the barrier phase is monotonically increasing: it is initialized to $0$ and incremented on each phase change.

\begin{observation}\label{observation:phase-monotone}
In every execution $E$ of the dynamic barrier with idle time, the barrier phase is an integer initialized to $0$ and increased monotonically by one throughout the execution.
\end{observation}

This follows because $\var{phase}$ is incremented only by {\tt trigger} and is not otherwise modified. Given this behavior, we can view the execution as partitioned into consecutive segments in which the barrier phase is constant. We may therefore prove claims by induction on the phase number, that is, we assume correctness for all configurations in $E(p)$ and then prove correctness for all configurations in $E(p+1)$. Next, we assert that at any configuration the field \var{size} equals the number of active processes.

\begin{observation}
\label{claim:size_active_threads}
In any execution $E$ of the dynamic barrier, and at any configuration $C$ in $E$, $\var{size}+\var{departing}$ equals the number of active processes.
\end{observation}

\begin{proof}
A process becomes active when it increments $\var{size}$ in \texttt{register}. Consider a process executing \texttt{leave}. If the condition at Line~\ref{line:leave_check_parity_2} is false, the process is not required to decrement $\var{remaining}$, and it becomes inactive when it decrements $\var{size}$ at Line~\ref{line:leave_decrease_size_2}. In this case, both the number of active processes and $\var{size}+\var{departing}$ decrease by one.

If the condition at Line~\ref{line:leave_check_parity_2} is true, the process remains abstractly active after decrementing $\var{size}$ and becomes a departing process. Thus, at Line~\ref{line:leave_decrease_size_2}, $\var{size}$ decreases by one and $\var{departing}$ increases by one, leaving their sum unchanged. When the process subsequently decrements $\var{remaining}$ at Line~\ref{line:leave_decrement_remaining_2}, it ceases to be departing and becomes inactive, so both the number of active processes and $\var{size}+\var{departing}$ decrease by one.

No other instruction changes the set of active processes or the value of $\var{size}+\var{departing}$. Hence, the claim follows.
\end{proof}

We pack the $\var{phMod4}$ bits together with $\var{size}$ in order to atomically record $\var{size}$ and increment $\var{phMod4}$ (modulo~4). We now formalize the connection between $\var{phMod4}$ and the barrier phase.

\begin{claim} \label{claim:parity}
Let $E=C_0,e_1,C_1,e_2,C_2,\ldots$ be an execution of the dynamic barrier with idle time, and let $p\in \mathbb{N}$ be a phase such that $t_{\var{init}}(E,p)<\infty$. Denote by $E_p$ the execution segment from $C_{t_{\var{init}}(E,p)}$ to $C_{t_{\var{init}}(E,p+1)-1}$. If $t_{\var{init}}(E,p+1)=\infty$, then $E_p$ is the suffix of $E$ starting at $C_{t_{\var{init}}(E,p)}$. Then, in every configuration $C\in E_p$, $\var{phMod4} \equiv_4 p$.
\end{claim}

\begin{proof}
Fix $E$ as above. For each $p$ with $t_{\var{init}}(E,p)<\infty$, let $E_p$ be as defined. We prove by induction on $p$ that for every $C\in E_p$, $\var{phMod4} \equiv_4 p$.

\emph{Base case ($p=0$).}
For all configurations from $C_0$ up to $C_{t_{\var{init}}(E,1)-1}$, $\var{phMod4} \equiv_4 0$. Indeed, $\var{phMod4}$ is initialized to $0$ and changes only in {\tt trigger}. The next change occurs when {\tt trigger} is invoked with $\var{phase}=0$, i.e., at the step defining $t_{\var{init}}(E,1)$. Hence, the first configuration in which $\var{phMod4}\equiv_4 1$ is $C_{t_{\var{init}}(E,1)}$, and the base case holds.

\emph{Induction step.}
Assume that for every $C\in E_p$, $\var{phMod4} \equiv_4 p$. By definition of $t_{\var{init}}(E,p+1)$, the configuration $C_{t_{\var{init}}(E,p+1)}$ immediately follows the step that increments $\var{phMod4}$ while $\var{phase}=p$. Since $C_{t_{\var{init}}(E,p+1)-1} \in E_p$, the induction hypothesis gives that $\var{phMod4} \equiv_4 p$ in $C_{t_{\var{init}}(E,p+1)-1}$ and therefore $\var{phMod4} \equiv_4 p+1$ in $C_{t_{\var{init}}(E,p+1)}$.
Thereafter, $\var{phMod4}$ remains unchanged until the next increment at $t_{\var{init}}(E,p+2)$. Thus, for every $C\in E_{p+1}$, $\var{phMod4} \equiv_4 p+1$.

This completes the proof by induction.
\end{proof}

Next, we establish an ordering for barrier activation and deactivation. Let $E$ be an execution and let $p\in\mathbb{N}$ be a barrier phase value. We use the variable $\var{sense}$ to prevent processes from proceeding when $\LSB(p)\neq \var{sense}$. This condition should hold until all processes that were active when $\var{size}$ was recorded in the last {\tt trigger} execution have either notified that they wish to move to the next phase or have left. We now show that $\var{sense}$ cannot be toggled more than once before the phase is incremented. Otherwise, additional blocking could occur within $E(p)$.

\begin{claim} \label{claim:sense_flip_once}
Let $E$ be an execution of the dynamic barrier with idle time, and let $p\in\mathbb{N}$ be any barrier phase value. Then there is at most one step in which $\var{sense}$ is flipped in $E(p)$.
\end{claim}

\begin{proof}
Let $E$ and $p$ be as in the claim. By definition of $E(p)$, the barrier phase value equals $p$ in every configuration of this segment. Let $e$ be a step taken by some process $q$ from a configuration in $E(p)$ in which it flips $\var{sense}$. By inspection of the code, this can occur only at Line~\mref{line:trigger_flip_sense_2} in {\tt trigger} or at Line~\mref{line:block_flip_sense_2} in \bfs. In the first case, the CAS can flip $\var{sense}$ only when its expected $\var{phase}$ equals $p$, and a successful CAS sets $\var{sense}$ to $\LSB(p)$. In the second case, $q$ flips $\var{sense}$ only if the \textsc{CAS} succeeds; the \textsc{CAS} succeeds only when $\var{phase}=\var{myPhase}$, so before step $e$ the local phase of $q$ is $p$. Hence, the write sets $\var{sense}\gets \LSB(\var{myPhase})=\LSB(p)$. In both cases, the value written to $\var{sense}$ is $\LSB(p)$. Therefore, within $E(p)$, $\var{sense}$ can only change from $!\LSB(p)$ to $\LSB(p)$ and thus can change at most once.
\end{proof}

We now establish that when {\tt trigger} increments the barrier phase, the barrier immediately becomes active, i.e., $\LSB(\var{phase})\neq \var{sense}$.

\begin{claim} \label{claim:sense_phase_conn}
Let $E$ be an execution of the dynamic barrier with idle time, and let $p\in \mathbb{N}$ with $p\ge 1$. Then, $\var{sense} \neq \LSB(p)$ in the first configuration of $E(p)$.
\end{claim}

\begin{proof}
By definition, $E(p)$ is the segment in which $\var{phase}=p$ in every configuration, and its first configuration is the one immediately after the step that increments $\var{phase}$ from $p-1$ to $p$. By inspection, the only instruction that increments $\var{phase}$ is Line~\mref{line:trigger_increase_phase_2} in {\tt trigger}, which does not modify $\var{sense}$. Hence, $\var{sense}$ is unchanged by the increment step itself.

We proceed by induction on $p$.

\emph{Base case ($p=1$).}
We must show that in the first configuration of $E(1)$, $\var{sense} \neq \LSB(1)$.
Since $\var{sense}$ is initialized to $0$ and can change in $E(0)$ only via deactivation:
(i) The deactivation CAS in {\tt trigger} at Line~\mref{line:trigger_flip_sense_2} cannot occur in $E(0)$ (the flip comes after the increment to $p=1$), and
(ii) \bfs\ flips $\var{sense}$ only if the \textsc{CAS} with $\var{phase}=\var{myPhase}$ succeeds, which then writes $\var{sense}\gets \LSB(\var{myPhase})=\LSB(0)=0$.
Thus, $\var{sense}$ remains $0$ throughout $E(0)$, so at the first configuration of $E(1)$ we have $\var{sense}=0 \neq \LSB(1)=1$.

\emph{Induction step.}
Assume the claim holds for $p$.
Let $e$ be the step leading to the first configuration $C$ of $E(p+1)$ (i.e., the step that increments $\var{phase}$ from $p$ to $p+1$).
By the precondition of {\tt trigger}, it is not invoked while the barrier is active; therefore, before $e$ the barrier is already deactivated in phase $p$.
By Claim~\ref{claim:sense_flip_once}, within $E(p)$ the value of $\var{sense}$ can change at most once.
By the induction hypothesis, at the first configuration of $E(p)$ we have $\var{sense} \neq \LSB(p)$; since deactivation must occur within $E(p)$ before $e$, $\var{sense}$ flips exactly once in $E(p)$ to match $\LSB(p)$.
Consequently, immediately before $e$ we have $\var{sense}=\LSB(p)$, and since $\LSB(p)\neq \LSB(p+1)$, immediately after $e$ (i.e., in $C$) we have $\var{sense} \neq \LSB(p+1)$.
\end{proof}

We now state the main invariants of the dynamic barrier with idle time. These invariants describe the behavior and local phases of participating processes. The local phases dictate how processes execute the barrier methods and allow us to analyze the implementation state throughout an execution. Specifically, (i) local phases cannot lag far behind the barrier phase (Invariant~\ref{inv:bound_from_below}); (ii) local phases cannot exceed the barrier phase except in specific segments (Invariant~\ref{inv:bound_from_above}); and (iii) participating processes must perform certain actions for the barrier to deactivate in a given phase (Invariant~\ref{inv:must_increase}).

\begin{claim} \label{claim:main_claim}
Let $E$ be an execution of the dynamic barrier with idle time.
The following invariants hold throughout $E$.
\begin{enumerate}
    \item \label{inv:bound_from_below}
    At any configuration $C$ in $E(p)$, for barrier phase $p \ge 0$, the local phase of every active process not executing {\tt register} in $C$ is at least $p-1$. For every active processes executing {\tt register} in $C$ that already performed the $\var{phase}$ read at Line~\ref{line:register_read_phase_2}, the local phase is at least $p-2$. If the barrier is inactive, then every active, operating process has local phase $p$. 
    \item \label{inv:bound_from_above}
    At any configuration $C$ in the segment from the first configuration in $E(p)$ to \conf{init}{p+1}, for $p \ge 0$, the local phase of every active process is at most $p$. At any configuration $C$ in the segment from \conf{init}{p+1} to the first configuration in $E(p+1)$, the local phase of all active and operating processes is at most $p$, and the local phase of all active and engaged processes is at most $p+1$.
    \item \label{inv:must_increase}
    Let $p \geq 1$ be a barrier phase. If $t_{\var{detect}}(E,p)<\infty$, let $E_p$ be the execution segment from \conf{init}{p} through $C_{t_{\var{detect}}(E,p)}$. Otherwise, let $E_p$ be the suffix of $E$ beginning at \conf{init}{p}. Then, the following properties hold: (a) If $t_{\var{detect}}(E,p)<\infty$, no process decrements $\var{remaining}$ outside \texttt{trigger} after step $t_{\var{detect}}(E,p)$ and before \conf{init}{p+1}. (b) At \conf{init}{p}, $\var{remaining}=-1$. (c) Every process that is active at $C_{t_{\var{init}}(E,p)}$ decrements $\var{remaining}$ outside \texttt{trigger} at most once in $E_p$. If  \\ $t_{\var{detect}}(E,p)<\infty$, every such process decrements $\var{remaining}$ exactly once. Moreover, if such a process remains active until $C_{t_{\var{detect}}(E,p)}$, then its local phase at that configuration is $p$. (d) Any process that becomes active after \conf{init}{p} and before \conf{init}{p+1} does not decrement $\var{remaining}$ outside \texttt{trigger} in $E_p$ and does not return from \texttt{register} before step $t_{\var{flip}}(E,p)$. Upon returning from \texttt{register}, its local phase is at least $p$.

\end{enumerate}
\end{claim}

\begin{proof}

We prove the claim by induction on the barrier phase value, addressing each invariant individually. For the base case, we establish the claims for $p=1$. For Invariant~\ref{inv:bound_from_below}, we must show that for every configuration in $E(p)$ the statements of the invariant hold. For Invariant~\ref{inv:bound_from_above}, we must show that the claim holds for two disjoint execution segments. For Invariant~\ref{inv:must_increase}, we must show that in $E_p$ the stated properties hold, that processes execute as described, and that the local-phase values are as specified. Since Invariants~\ref{inv:bound_from_below} and~\ref{inv:bound_from_above} should also hold for $p=0$, we address this at the end of the base case. For the induction step, we assume that all invariants hold for all barrier phase values up to $p$ and prove that each invariant holds for $p+1$.

Because Observation~\ref{observation:phase-monotone} shows that the phase increases monotonically by one, $E(p+1)$ and $E_{p+1}$ follow $E(p)$ and $E_p$ respectively. Induction on the phase is therefore valid.

\textbf{Base case.}

\textbf{Invariant~\ref{inv:must_increase}.} Let $q$ be an active process. We divide the analysis into cases based on when $q$ registered with the barrier and became active at Line~\mref{line:register_increase_size_2}, and which barrier phase it read at Line~\mref{line:register_read_phase_2}.

Let $e_1$ be the step in which $q$ became active, and $e_2$ the step in which it read the phase. By inspection of {\tt register}, $e_1$ precedes $e_2$ because a process becomes active when it increments $\var{size}$. There may be multiple registration invocations by the same process in this segment. The analysis applies to each instance, including the case where a process leaves and re-registers in the same phase or segment. We examine the execution only up to configuration \conf{init}{2}, which marks the end of the segment of interest.

If $e_1$ occurs after step $t_{\var{init}}(E,1)$ and before \step{init}{2}, then $q$ became active in $E_1$. We must show that $q$ does not return from {\tt register} before $t_{\var{flip}}(E,1)$ and that it does not decrement $\var{remaining}$ outside {\tt trigger} before $C_{t_{\var{init}}(E,2)}$. Since $q$ became active after step $t_{\var{init}}(E,1)$, it reads $\var{phMod4}=1$ at Line~\mref{line:register_increase_size_2}. The phase value read at $e_2$ can be $0$, $1$, or greater than $1$ (in the latter case the claim is trivial). If it reads phase $1$, it proceeds to \bfs. Because $\var{sense}$ is initialized to $0$, we have $\var{sense}\neq \LSB(\var{myPhase})$ for $q$ until the barrier becomes inactive in phase $1$ (i.e., until $t_{\var{flip}}(E,1)$). Therefore, $q$ evaluates the condition at Line~\mref{line:block_loop_start_2} as true until that step and remains in the loop. After $q$ returns from \bfs, and hence from {\tt register}, its local phase is $1$, and it could only possibly decrement $\var{remaining}$ by invoking {\tt await} or {\tt leave}. Invoking {\tt await} does not allow it to decrement $\var{remaining}$, since the barrier is inactive at that point (for phase $1$), so $\var{sense}=\LSB(1)$ and {\tt await} returns immediately until the phase is incremented to $2$. Invoking {\tt leave} also does not allow it to decrement $\var{remaining}$, because if the decrement of $\var{size}$ at Line~\mref{line:leave_decrease_size_2} occurs before \step{init}{2}, then $\var{tempPhMod4}=1$, and since the local phase is $1$, the condition at Line~\mref{line:leave_check_parity_2} is false. Thus, no decrements of $\var{remaining}$ are possible, and the invariant holds. If $q$ reads phase $0$, then Line~\mref{line:register_check_parity_bigger_2} is true and the local phase is incremented to $1$; the analysis then follows the previous case.

Before analyzing the case $e_1$ prior to step $t_{\var{init}}(E,1)$, we examine $\var{remaining}$.
If there were no active processes at $t_{\var{init}}(E,1)$, the invariant holds vacuously. Otherwise, when $\var{phMod4}$ is incremented to $1$ we have $\var{remaining}=-1$. That is because no process can decrement $\var{remaining}$ other than this single decrement in {\tt trigger} before the increment to $\var{phMod4}$ occurs (shown below). Then the recorded value of $\var{size}$, plus 1 to offset the earlier decrement, is added to $\var{remaining}$, making its value equal to the recorded value of $\var{size}$. Consider the process that deactivates the barrier in phase $1$. We claim it must detect $\var{remaining}=0$ after \conf{init}{1}. If detection occurs in {\tt trigger}, this is immediate since $\var{phMod4}$ is incremented before the check at Line~\mref{line:trigger_check_active_threads_2}. We refer to the base case $p=0$ in~\ref{base_case_p=0}, which is proved independently of this invariant. It shows that Invariants~\ref{inv:bound_from_above} and~\ref{inv:bound_from_below} also hold for $p=0$. Thus, the local phase of all active processes cannot exceed $0$ before \conf{init}{1}. Therefore, any process that detects $\var{remaining}=0$ before \conf{init}{1} must have local phase $0$ and therefore fails the \textsc{CAS} at Line~\mref{line:block_flip_sense_2}, since by the definition of \step{detect}{1} the barrier phase must be $1$. We now also claim that the process that deactivates the barrier must detect $\var{remaining}=0$ after the recorded value of $\var{size}$ has been added to it. Because $\var{remaining}$ is pre-decremented to $-1$ before $\var{phMod4}$ is incremented, and processes outside {\tt trigger} only decrement $\var{remaining}$, the process that deactivates the barrier in phase $1$ cannot detect $\var{remaining}=0$ after \conf{init}{1} and before $\var{remaining}$ is updated by adding the recorded $\var{size}$ (plus $1$). We already showed that processes becoming active after $t_{\var{init}}(E,1)$ cannot decrement $\var{remaining}$ before $t_{\var{detect}}(E,1)$. Thus, for $\var{remaining}$ to reach $0$ after the recorded $\var{size}$ is added, it must be decremented by processes that were active before $t_{\var{init}}(E,1)$. It suffices to show that each such process can decrement $\var{remaining}$ at most once before $t_{\var{init}}(E,2)$; hence all of them must decrement exactly once for $\var{remaining}$ to reach $0$, and these decrements must occur before $t_{\var{detect}}(E,1)$.

Now consider the case $e_1$ prior to step $t_{\var{init}}(E,1)$.
Again, we analyze by the phase read at Line~\mref{line:register_read_phase_2}. If $q$ reads phase $0$, it proceeds to \bfs\ without satisfying any {\tt register} condition. If $\var{sense}=1$, then the barrier was deactivated in phase $1$ and $\var{sense}$ was changed in $E(1)$ (by Claims~\ref{claim:sense_phase_conn} and~\ref{claim:sense_flip_once}, $\var{sense}\neq \LSB(1)$ in the first configuration of $E(1)$ and can change at most once in each $E(p)$, so it cannot change in $E(0)$). Therefore, $\var{sense}$ cannot change again in $E(1)$, and $q$ remains in the loop in \bfs\ at least until the phase is incremented. Thus, it does not decrement $\var{remaining}$ before $t_{\var{init}}(E,2)$. If $\var{sense}=0$ (the initial value), when $q$ evaluates the condition at Line~\mref{line:block_loop_start_2}, it simply returns from \bfs, and hence from {\tt register}. Then $q$ can only decrement $\var{remaining}$ by invoking {\tt await} or {\tt leave}. If $q$ invokes {\tt await} before the phase advances to 1, the method returns because $\var{sense} = 0$. When invoking {\tt leave}, a decrement occurs only if the $\var{phMod4}$ read during the decrement of $\var{size}$ differs from $q$’s local phase. Since its phase is $0$, a decrement can occur only if the decrement of $\var{size}$ happens after \step{init}{1}. If $q$ leaves, and does decrement $\var{remaining}$ in {\tt leave}, any subsequent registration before \step{init}{2} does not cause a decrement to $\var{remaining}$, as shown before. After the phase is incremented to $1$, if $q$ invokes {\tt await}, it increments its local phase to $1$, decrements $\var{remaining}$, and proceeds to \bfs, where it remains until $\var{sense}=1$, i.e., until the barrier becomes inactive in phase $1$. After returning from \bfs\ and {\tt await}, any further calls to {\tt await} return immediately until the phase is incremented to $2$, since $\var{sense}$ cannot change again in $E(1)$ (Claim~\ref{claim:sense_flip_once}). If $q$ then invokes {\tt leave}, a decrement to $\var{remaining}$ cannot happen before \step{init}{2}, since the $\var{tempMod}$ read at Line~\mref{line:leave_decrease_size_2} would be $1$, matching the local phase. Therefore, in this case $q$ decrements $\var{remaining}$ once after $C_{t_{\var{init}}(E,1)}$, and does not decrement it again before $C_{t_{\var{init}}(E,2)}$.

We now analyze the case where the phase read was $1$. Here $\var{tempMod} \equiv_4 \var{myPhase}-1$, so $q$ decrements $\var{remaining}$ in {\tt register} by evaluating Line~\mref{line:register_check_parity_smaller_2} as true. The process then continues to \bfs, looping until the barrier becomes inactive in phase $1$, since its local phase is $1$. It then returns from {\tt register}, and the analysis matches the previous case of returning from {\tt await} with local phase $1$.

Thus, we have proved the invariant for the base case. We showed that no decrements of $\var{remaining}$ are possible before $\var{phMod4}$ is incremented, and hence at \conf{init}{1} we have $\var{remaining}=-1$. The active processes decrement $\var{remaining}$ as they should, and their local phases are as stated in the invariant. Moreover, if a process leaves and re-registers, it cannot \emph{decrement} $\var{remaining}$ twice: if the decrement occurred before the process left, it occurred after \step{init}{1}, and any later re-registration occurs after \step{init}{1}, so it does not decrement $\var{remaining}$ again. Active processes that were already active before \conf{init}{1} must decrement $\var{remaining}$ before $E(1)$ concludes. For that reason, they cannot read a barrier phase other than $0$ or $1$ at Line~\mref{line:register_read_phase_2}. We do not claim that processes becoming active after \conf{init}{1} cannot read another phase, but we have shown that they cannot decrement $\var{remaining}$ before \conf{init}{2} under the assumption that they read phase $0$ or $1$ (since \conf{init}{2} precedes the first configuration in $E(2)$). We have also shown that when they finish registration, their local phase is at least $1$. Thus, the invariant holds.

    \textbf{Invariant~\ref{inv:bound_from_below}.}
The first part is immediate: in every configuration of $E(1)$, every active process has local phase at least $0$. Upon registration, a process's local phase is initialized to at least the initial barrier phase, which is $0$, and local phases only increase thereafter. We now show that from the step where the barrier becomes inactive in phase $1$ (i.e., \step{flip}{1}) until the phase is incremented to $2$ (i.e., the first configuration in $E(2)$), all active, operating processes have local phase $1$. By Invariant~\ref{inv:must_increase}, every process active at $t_{\var{detect}}(E,1)$ has local phase at least $1$ once it returns from the relevant barrier method ({\tt await} if it was active before \conf{init}{1}, or {\tt register} if it became active after). If a process returned from {\tt await}, its local phase is exactly $1$, since it does not change after $\var{remaining}$ is decremented in {\tt await}. If some process returned from {\tt register} with local phase greater than $1$ (before the first configuration in $E(2)$), then it must have read the barrier phase as $1$ (the local phase can increase by at most $1$ in {\tt register}) and, to increase its phase, must have evaluated Line~\mref{line:register_check_parity_bigger_2} as true. Thus, $\var{tempMod}=2$ for this process. By Claim~\ref{claim:parity}, this is possible only if it incremented $\var{size}$ after \step{init}{2}; but then it would be blocked in \bfs\ until \step{flip}{2}, because after deactivation in phase $1$ we have $\var{sense}=\LSB(1)\neq \LSB(2)$ and the condition at Line~\mref{line:block_loop_start_2} remains true. Therefore, any process operating after \step{flip}{1} in $E(1)$ must also have returned from {\tt register} with local phase $1$.

Moreover, if any such process invokes {\tt await} before the phase is incremented to $2$, the call returns immediately; and if it leaves and re-registers, it can be assigned local phase $1$ only, unless it registers after \step{init}{2}, which, as explained above, prevents it from operating until \conf{flip}{2}. Hence, the invariant holds.

\textbf{Invariant~\ref{inv:bound_from_above}.}
By Invariant~\ref{inv:must_increase}, any process that is active before \conf{init}{1} must decrement $\var{remaining}$ before \step{detect}{1}, and its local phase is $1$ at that configuration. If, after returning from the barrier method, it invokes {\tt await}, the call returns immediately and the local phase does not change until the barrier phase is incremented to $2$ (i.e., until the first configuration in $E(2)$). Therefore, for these processes the claim holds. Let $q$ be a process that registers after \conf{init}{1} and before \conf{init}{2}. By the same invariant, $q$ remains in {\tt register} until the barrier becomes inactive in phase $1$. Note that if it reads the barrier phase as $2$, it must be in $E(2)$, which is outside the segment under consideration; therefore, at Line~\mref{line:register_read_phase_2} it can only read $0$ or $1$. If it reads $0$, it evaluates Line~\mref{line:register_check_parity_bigger_2} as true and changes its local phase to $1$. In both cases, {\tt register} proceeds to invoke \bfs, where the process remains until the barrier becomes inactive in phase $1$. Therefore, it returns from {\tt register} with local phase $1$, and it cannot change its local phase (without leaving) until the first configuration in $E(2)$. Hence, the claim holds in this case as well.

The last case is when $q$ registers after \conf{init}{2} and before the first configuration of $E(2)$. If it reads the barrier phase as $2$ at Line~\mref{line:register_read_phase_2}, then the invariant for phase value $p=1$ already holds. If it reads $1$, then Line~\mref{line:register_check_parity_bigger_2} is true and $q$ updates its local phase to $2$. Since the barrier is already inactive in phase $1$ but not yet inactive in phase $2$, the process remains in the loop in \bfs\ until the barrier deactivates in phase $2$. Thus, $q$’s local phase may exceed $1$, but it is blocked in a barrier method and hence engaged. This case can occur only after \conf{init}{2}. This concludes the proof of the invariant.

\textbf{The case $p=0$.}\label{base_case_p=0}
We have proved the base case for $p=1$ for all invariants. We now discuss $p=0$ for the specified invariants. In $E(0)$, processes that register before \conf{init}{1} cannot change their local phase in {\tt register}; thus, if they operate in $E(0)$, their local phase must be $0$. Then, every {\tt await} invocation immediately returns until $E(1)$ begins, and Invariant~\ref{inv:bound_from_below} holds. If they register after \conf{init}{1}, they may still read the barrier phase as $0$, but then Line~\mref{line:register_check_parity_bigger_2} evaluates to True and they update their local phase to $1$, which keeps them blocked in \bfs\ until the barrier becomes inactive in phase $1$. Thus, Invariant~\ref{inv:bound_from_above} also holds.

\textbf{Induction step.}
We now prove the induction step. We assume that all invariants in Claim~\ref{claim:main_claim} hold for barrier phase $p\ge 1$, and we establish them for phase $p+1$.

\textbf{Invariant~\ref{inv:must_increase}.}
First, we show that any process that registers after \conf{init}{p+1} and before \conf{init}{p+2} does not decrement $\var{remaining}$ in the segment between \conf{init}{p+1} and \conf{init}{p+2}, remains in {\tt register} until \step{flip}{p+1}, and completes registration with local phase at least $p+1$.

Let $q$ be such a process. Then $q$ becomes active after \conf{init}{p+1} and before \conf{init}{p+2}. By Claim~\ref{claim:parity}, at Line~\mref{line:register_increase_size_2} we have $\var{tempMod} \equiv_4 p+1$. Because local phases only increase, for $q$ to end registration with local phase $<p+1$, it would have to read phase $p$ at Line~\mref{line:register_read_phase_2} (the smallest possible value after \conf{init}{p+1}). In that case $\var{tempMod} \equiv_4 \var{myPhase}+1$ for $q$, so Line~\mref{line:register_check_parity_bigger_2} holds and $q$ increments its local phase to $p+1$. Thus, any $q$ that registers after \conf{init}{p+1} enters \bfs\ with local phase $p+1$. Since deactivation for phase $p$ occurred before \conf{init}{p+1}, we have $\var{sense}=\LSB(p)\neq \LSB(p+1)$, so $q$ remains in the loop in \bfs\ until \step{flip}{p+1}. After returning from {\tt register}, $q$ cannot decrement $\var{remaining}$ via {\tt await}, since the barrier is then inactive, and it will not be active again until the next phase increment, which is after \conf{init}{p+2}. Hence, the invariant holds for processes that become active after \conf{init}{p+1}.

We now handle processes active before \conf{init}{p+1}. First, we show that $\var{remaining}=-1$ at \conf{init}{p+1}. At \conf{detect}{p} some process observes $\var{remaining}=0$, and by the induction hypothesis no process decrements it outside {\tt trigger} until \conf{init}{p+1}; before \conf{init}{p+1}, the {\tt trigger} process decrements it once at Line~\mref{line:trigger_decrement_remaining_2}. The base-case analysis applies here as well: before \conf{init}{p+1}, every active process has local phase at most $p$, so the process that will deactivate phase $p+1$ cannot both detect $\var{remaining}=0$ and succeed in the \textsc{CAS} within the same loop iteration in \bfs\ prior to \conf{init}{p+1}, because by the definition of \step{detect}{p+1} the barrier phase at that step is $p+1$. Since processes outside {\tt trigger} can only decrement $\var{remaining}$, and its value is $-1$ just before \conf{init}{p+1}, the \step{detect}{p+1} must occur after $\var{remaining}$ is increased by the recorded $\var{size}$ (plus 1). If each process active at \conf{init}{p+1} can decrement $\var{remaining}$ at most once before \conf{init}{p+2}, then all of them must decrement exactly once before \conf{detect}{p+1} for $\var{remaining}$ to reach $0$.

Let $q$ be active before \conf{init}{p+1}. We distinguish cases according to when $q$ most recently became active.

\emph{Case 1: $q$ became active before \conf{init}{p}.}
By the induction hypothesis, $q$ decrements $\var{remaining}$ before \conf{detect}{p} and, upon returning from its barrier method, has local phase $p$. After \conf{init}{p+1}, it can decrement $\var{remaining}$ only via {\tt await} or {\tt leave}. If it leaves, then at Line~\mref{line:leave_decrease_size_2} we read $\var{tempPhMod4} \equiv_4 p+1$; $q$ decrements $\var{remaining}$ only if its local phase is $p$ (i.e., it has not yet invoked {\tt await} in $E(p+1)$). If it later re-registers, that registration occurs after \conf{init}{p+1}, so no further decrement occurs. If instead $q$ invokes {\tt await} after the phase becomes $p+1$, the barrier is active and {\tt await} increments $q$’s local phase to $p+1$ and decrements $\var{remaining}$. It then unblocks when phase $p+1$ deactivates, and subsequent {\tt await} calls return without effect until phase $p+2$. Because the decrement in {\tt await} occurs after the local-phase increment, at \conf{detect}{p+1} $q$ has local phase $p+1$. Thus, the invariant holds in this case.

\emph{Case 2: $q$ registers after \conf{init}{p}.}
If at Line~\mref{line:register_read_phase_2} it reads phase $p$, it proceeds to \bfs, unblocks when phase $p$ deactivates, and returns with local phase $p$. (Even if phase $p+1$ also deactivates while $q$ is still in \bfs, it remains blocked until phase $p+2$ deactivates; thus it cannot decrement $\var{remaining}$ in the segment under discussion, and phase $p+1$ cannot deactivate before $q$ returns from {\tt register}.) After returning, the analysis is identical to Case~1.

If $q$ reads phase $p+1$, then Line~\mref{line:register_check_parity_smaller_2} holds, so it decrements $\var{remaining}$ (with local phase $p+1$) and proceeds to \bfs. From there, the argument is the same as in the preceding post-\conf{init}{p+1} case above: no further decrements to $\var{remaining}$ occur in this segment, so $q$ performs at most one decrement here.

If $q$ reads a phase $>p+1$, this can happen only after \conf{init}{p+2}, and the invariant holds trivially. This completes the proof of the invariant for the induction step.

\textbf{Invariant~\ref{inv:bound_from_below}.}
Assume, for the sake of contradiction, that there is a configuration $C\in E(p+1)$ with an active process $q$ whose local phase is $<p-1$ after reading the global phase in its latest registration. If $q$ became active before \conf{init}{p}, then, by the induction hypothesis for Invariant~\ref{inv:must_increase} of Claim~\ref{claim:main_claim}, its local phase is $p$ at \conf{detect}{p}, which precedes $C$, a contradiction. If $q$ became active after \conf{init}{p}, and has performed the $\var{phase}$ read at Line~\ref{line:register_read_phase_2}, it cannot read a barrier phase smaller than $p-1$, and since local phases are non-decreasing, we again obtain a contradiction. Hence, every active process has local phase at least $p-1$ after reading the $\var{phase}$ in its latest registration.

Next, suppose there is a configuration $C\in E(p+1)$ with an active process $q$ whose local phase equals $p-1$. By the same reasoning, $q$ could not have been active before \conf{init}{p}. Thus, $q$ registered after \conf{init}{p}, and by using the induction hypothesis on Invariant~\ref{inv:must_increase} of Claim~\ref{claim:main_claim}, upon completing {\tt register} its local phase is at least $p$. Therefore, at $C$ the process $q$ must still be within {\tt register}.

It remains to show that, whenever the barrier is inactive, all active and operating processes have local phase $p+1$. Assume, for the sake of contradiction, that there is a configuration $C\in E(p+1)$ in which the barrier is inactive and some active, operating process $q$ has local phase  $<p+1$. Process $q$ cannot have been active before \conf{init}{p+1}; otherwise, by Invariant~\ref{inv:must_increase} of Claim~\ref{claim:main_claim}, its local phase would be $p+1$ by \conf{detect}{p+1}. Hence, $q$ registered after \conf{init}{p+1}. By the same invariant, upon completing {\tt register} its local phase is at least $p+1$, and it does not operate until it returns from {\tt register}. This contradicts the assumption that $q$ is operating at $C$ with local phase $<p+1$. Therefore, this part of the invariant holds as well.

\textbf{Invariant~\ref{inv:bound_from_above}.}
By Invariant~\ref{inv:must_increase}, if a process is active before \conf{init}{p+1}, then at \conf{detect}{p+1} its local phase is $p+1$. Since local phases are non-decreasing, its local phase cannot increase in the segment from \conf{init}{p+1} to \conf{flip}{p+1}. The process then returns from the barrier method in which it decremented $\var{remaining}$ with local phase $p+1$, and it cannot increment its phase in {\tt await} until the first configuration in $E(p+2)$. Thus, for these processes the claim holds.

Let $q$ be a process that registers after \conf{init}{p+1} and before \conf{init}{p+2}. If it reads $p+2$ at Line~\mref{line:register_read_phase_2}, the claim clearly holds, since this can occur only after the first configuration in $E(p+2)$. Otherwise, it reads the barrier phase as $p$ or $p+1$. If it reads $p$, then $q$ evaluates Line~\mref{line:register_check_parity_bigger_2} as true and increments its local phase to $p+1$. In both cases, $q$ proceeds to \bfs\ and is unblocked when the barrier becomes inactive in phase $p+1$. The analysis then follows the previous case.

The final case, where a process registers after \conf{init}{p+2}, is the only one in which the process’s local phase can exceed the barrier phase. If it reads the barrier phase as $p+1$, it evaluates Line~\mref{line:register_check_parity_bigger_2} as true and increments its local phase to $p+2$ before proceeding to \bfs. If this occurs before {\tt trigger} increments $\var{phase}$ (even though $\var{phMod4}$ has already been incremented), then the process’s local phase is $p+2$ while the barrier phase is still $p+1$. The process remains blocked in \bfs\ until the barrier phase is incremented to $p+2$ and the barrier becomes inactive. Thus, it cannot increment its phase again before the barrier phase catches up. This concludes the proof of this invariant.

Since we have established all the invariants of this claim for every execution segment associated with phase $p+1$, the induction step is valid, and the correctness of the claim follows.

\end{proof}

As a consequence of the main invariants (Claim~\ref{claim:main_claim}), we can now establish a relationship between the local phases of operating processes and the barrier’s phase and activity status.

\begin{claim} \label{claim:thread_barrier_phase}
In any execution $E$ of the dynamic barrier with idle time, if there is a configuration $C$ in which an active, operating process $q$ has local phase $p$, then one of the following holds at $C$:
\begin{enumerate}
    \item The barrier phase is $p+1$ and the barrier is active.
    \item The barrier phase is $p$ and the barrier is inactive.
\end{enumerate}
\end{claim}

\begin{proof}

Let $E$, $q$, and $p$ be as in the claim.
By Invariant~\ref{inv:bound_from_below} of Claim~\ref{claim:main_claim}, for every $c\in\mathbb{N}$ and every configuration in $E(c)$, all active processes not executing {\tt register} have local phase at least $c-1$. Since $q$ is operating with local phase $p$ at $C$, it is not executing {\tt register}; hence the barrier phase at $C$ is at most $p+1$.
By Invariant~\ref{inv:bound_from_above} of Claim~\ref{claim:main_claim}, for every $c\in\mathbb{N}$ and every configuration in $E(c)$, the local phase of all active, operating processes is at most $c$; thus the barrier phase at $C$ is at least $p$.
Therefore, the barrier phase at $C$ is either $p$ or $p+1$.
We now show that if $\var{phase}=p$ the barrier is inactive, and if $\var{phase}=p+1$ the barrier is active.

\textbf{If $\var{phase}=p+1$.}
Assume for contradiction that the barrier is inactive at $C$.
By Invariant~\ref{inv:bound_from_below} of Claim~\ref{claim:main_claim}, all active, operating processes then have local phase $p+1$ at $C$, contradicting that $q$ operates with local phase $p$.
Hence, the barrier must be active at $C$.

\textbf{If $\var{phase}=p$.}
Assume for contradiction that the barrier is active at $C$.
Let $C'$ be the configuration immediately after $q$’s local phase became $p$.
The update to $p$ can occur only in {\tt register} or {\tt await}.

\emph{Case A: the update occurs in {\tt await}.}
Then $q$ invoked {\tt await} with local phase $p-1$ (since {\tt await} increments the local phase by exactly $1$).
Let $n$ be the index of the step in which $q$ evaluated the condition at Line~\mref{line:await_check_barrier_phase_2}; at that step the barrier was active, and the barrier phase was either $p$ or $p-1$ (it cannot be higher, since upon return from {\tt await} the barrier phase is $p$).

If the phase was $p$ at step $e_n$, then $\var{sense} \neq \LSB(p)$.
After $q$ increments its local phase to $p$, decrements $\var{remaining}$, and enters \bfs, it evaluates $\var{sense} \neq \LSB(\var{myPhase})$ until the barrier deactivates at phase $p$.
Thus, $q$ cannot return from {\tt await} while the barrier is still active at phase $p$, contradicting the assumption about $C$.

If the phase was $p-1$ at step $e_n$, then in $C_n$ the barrier is still at phase $p-1$ and active (i.e, $\var{sense} \neq \LSB(p-1)$).
From $C_n$, consider a $q$-only schedule $\sigma$ (only $q$ takes steps).
Under $\sigma$, $q$ updates its local phase to $p$, then executes \bfs\ and evaluates the loop condition at Line~\mref{line:block_loop_start_2} as false (since $\var{sense}=\LSB(p)$), and eventually returns from \bfs\ and {\tt await} and resumes operating \emph{before} the phase increments.
This yields a configuration with phase $p-1$ while $q$ is operating at local phase $p$, contradicting Invariant~\ref{inv:bound_from_above} of Claim~\ref{claim:main_claim}.
Thus, the update to $p$ cannot have occurred in {\tt await}.

\emph{Case B: the update occurs in {\tt register}.}
Then $q$ read the barrier phase in {\tt register} as either $p$ or $p-1$ (the local phase can increase by at most one within {\tt register}).

If the phase was $p$ when read, then $C'$ is the configuration after that read.
By Claims~\ref{claim:sense_phase_conn} and~\ref{claim:sense_flip_once}, in each phase the barrier is active at the first configuration of $E(c)$ and, once deactivated, remains inactive for the rest of $E(c)$.
Since the barrier is active at $C$ in phase $p$, it is also active earlier in $E(p)$ -- in particular, when $q$ evaluates the condition at Line~\mref{line:block_loop_start_2} in \bfs.
Therefore, $q$ blocks and cannot return from {\tt register} while the barrier is still active, a contradiction.

If the phase was $p-1$ when read, then upon return from {\tt register} the local phase of $q$ is at most $p$.
Since we are in the subcase where $q$’s local phase changes to $p$ within {\tt register}, the condition at Line~\mref{line:register_check_parity_bigger_2} must hold.
Thus, $\var{tempMod} \equiv_4 p$, and by Claim~\ref{claim:parity} the increment of $\var{size}$ by $q$ occurred after $t_{\var{init}}(E,p)$.
Hence, the barrier has already deactivated in phase $p-1$, and $\var{sense}=\LSB(p-1) \neq \LSB(p)$.
When $q$ proceeds to \bfs, it remains blocked until the barrier deactivates in phase $p$, again contradicting that $q$ is operating at $C$ while the barrier is active in phase $p$.

In all cases we reach a contradiction.
Therefore, if $\var{phase}=p$ at $C$, the barrier must be inactive.
This completes the proof.

\end{proof}

\subsection{Safety} \label{sec:proof_safety}

In the following subsections, we show that our implementation satisfies the safety and progress properties defined above. We use the claims established above and begin with the safety property.

\begin{theorem}[Safety]\label{claim:safety}
The multi-word design of the dynamic barrier with idle time presented in this paper is \emph{safe}.
\end{theorem}

\begin{proof}
Let $E, C, p$, and $q$ be as in the safety definition. Claim~\ref{claim:thread_barrier_phase} implies that at $C$ either (1) the barrier phase is $p+1$ and the barrier is active, or (2) the barrier phase is $p$ and the barrier is inactive. Thus, the first safety condition holds. We now show that safety conditions 2 and 3 hold. If $p=0$, the two safety conditions trivially hold, since every process’s local phase is at least $0$. Thus, we assume that $p>0$.

\textbf{Safety condition 3.}
Assume for the sake of contradiction that there exists a process $r$ with local phase $p'<p$ that is not executing {\tt register} at $C$. By Invariant~\ref{inv:bound_from_below} of Claim~\ref{claim:main_claim}, the barrier phase at $C$ must be $p'$ or $p'+1$. Combined with Claim~\ref{claim:thread_barrier_phase}, which gives $p$ or $p+1$, we obtain $p'=p-1$ and the barrier phase $=p$ (inactive). Hence, \conf{detect}{p} occurs before $C$. Let $C'$ be the configuration immediately after the most recent step prior to $C$ in which $r$ became active.

If $C'$ precedes \conf{detect}{p}, then $r$ is active before \conf{detect}{p}. By Invariant~\ref{inv:must_increase} of Claim~\ref{claim:main_claim}, if $r$ has been active since $C_{t_{\var{init}}}(E,p)$, its local phase is $p$ at \conf{detect}{p}; otherwise, $r$ is executing {\tt register}, and upon return its local phase is at least $p$. Since at $C$, process $r$ is not executing {\tt register} and local phases are non-decreasing, its local phase is at least $p$, a contradiction.

If \conf{detect}{p} precedes $C'$, then $r$ reads the barrier phase within $E(p)$ and thus sets its local phase to $p$ in {\tt register} (Line~\mref{line:register_read_phase_2}). Therefore, upon returning from {\tt register}, its local phase cannot be smaller than $p$, which is a contradiction. This proves safety condition~3.

\textbf{Safety condition 2.}
Assume for contradiction that there exists a process $r$ executing {\tt register} at $C$ that would return with a local phase $p'<p$. We distinguish cases according to the barrier phase at $C$.

If $r$ has not yet executed the phase read at
Line~\ref{line:register_read_phase_2}, then, since the barrier phase
is non-decreasing, it subsequently reads a phase value at least
$p$. Its local phase therefore cannot be smaller than $p$ when
\texttt{register} returns. We may thus assume that $r$ has already
performed the phase read, in which case Invariant~\ref{inv:bound_from_below} applies.

If the barrier phase is $p+1$, then by Invariant~\ref{inv:bound_from_below} of Claim~\ref{claim:main_claim}, $r$’s local phase at $C$ is at least $p-1$. Since $p'<p$, necessarily $p'=p-1$. In {\tt register}, a process’s local phase can increase by at most one from the value assigned at Line~\mref{line:register_read_phase_2}, so $r$ read the barrier phase as $p-2$ or $p-1$. If it read $p-2$, then $r$ is active at \conf{init}{p}; by Invariant~\ref{inv:must_increase} of Claim~\ref{claim:main_claim}, at \conf{detect}{p} its local phase is $p$, and by monotonicity it cannot return with a phase smaller than $p$. If it read $p-1$, then either $r$ was already active before \conf{init}{p} (the same argument applies), or it became active after \conf{init}{p} but before \conf{init}{p+1}. In the latter case, by Claim~\ref{claim:parity}, at Line~\mref{line:register_increase_size_2} it evaluates $\var{tempMod} \equiv_4 p$, so $\var{tempMod} \equiv_4 \var{myPhase}+1$ for $r$. Therefore, the condition at Line~\mref{line:register_check_parity_bigger_2} is evaluated as True, and $r$ increments its local phase to $p$ before proceeding to \bfs\ and later returning from {\tt register}. Both subcases contradict the assumption $p'<p$.

If the barrier phase is $p$ (and the barrier is inactive), consider two cases. If $r$ became active after \conf{init}{p}, then by Invariant~\ref{inv:must_increase} of Claim~\ref{claim:main_claim}, upon returning from {\tt register} its local phase is at least $p$. Otherwise, if $r$ was active before \conf{init}{p}, the same invariant implies that its local phase is $p$ at \conf{detect}{p}; since it returns after that configuration and local phases are non-decreasing, it returns with local phase at least $p$. This again contradicts $p'<p$.

Thus, safety condition~2 also holds. Since all safety conditions are satisfied, the theorem follows.
\end{proof}

\subsection{Progress}\label{sec:proof_progress}
We now show that the presented implementation satisfies progress.
\begin{theorem}[Progress]\label{claim:progress}
The dynamic barrier with idle time implementation provided in this paper satisfies the progress property assuming that at most $2^{62}-1$ processes are simultaneously active.
\end{theorem}

\begin{proof}
We first observe that \texttt{trigger} executes a constant number
of shared-memory operations. Therefore, \texttt{trigger} is
wait-free, and the \emph{progress on initiation} property is
satisfied.

We now prove \emph{progress on completion}. Let $E$, $C$, and $p$ be as in Definition~\ref{def:progress}. Thus, in
configuration $C$, the barrier is active in Phase~$p$, and
$\var{Remaining}=0$. We must show that Phase~$p$
is eventually deactivated. Consider the invocation of \texttt{trigger} that advances the
barrier phase from $p-1$ to $p$. If this invocation evaluates
the condition at Line~\ref{line:trigger_check_active_threads_2} as true, it attempts to set $\var{sense}=\LSB(p)$ using the CAS at Line~\ref{line:trigger_flip_sense_2}. If the CAS succeeds, the barrier is deactivated in Phase~$p$. If it fails, the $\langle\var{sense},\var{phase}\rangle$ word has changed since it was modified at Line~\ref{line:trigger_increase_phase_2}. No other \texttt{trigger} operation can execute while the barrier is active, so the phase cannot have advanced beyond $p$. Therefore, another process must already have set $\var{sense}=\LSB(p)$ and deactivated the barrier. In either case, Phase~$p$ is deactivated, and the claim follows.

We therefore consider the case in which deactivation must be performed by a process executing \bfs. By the refinement mapping, while the barrier is active, $\var{Remaining}
= \var{remaining}$.

Since configuration $C$ satisfies $\var{Remaining}=0$, it follows immediately that \[ \var{remaining}=0 \] in configuration $C$. Thus, the progress condition can hold only when no active process is still required to decrement $\var{remaining}$. This includes processes that have not yet cooperated through \texttt{await} or \texttt{register}, as well as a process that has decremented the implementation-level $\var{size}$ in \texttt{leave} but has not yet performed its required decrement of $\var{remaining}$. Such a leaving process remains abstractly active and is still counted in $\var{Remaining}$ until that decrement occurs.

It remains to show that some process eventually detects this
value and deactivates the barrier. Assume, for contradiction,
that Phase~$p$ is never deactivated after $C$. No subsequent
\texttt{trigger} invocation can then occur, since
\texttt{trigger} may be invoked only while the barrier is
inactive. Moreover, only finitely many \texttt{leave} invocations can occur without intervening registrations. Without intervening \texttt{register} invocations, each process can
invoke \texttt{leave} at most once, and each \texttt{leave} invocation
contains only a constant number of steps. Therefore, in the absence of
new registrations, \texttt{leave} invocations can account for only
finitely many barrier-operation steps.

Every process that invokes \texttt{register} after $C$ becomes active
at Line~\ref{line:register_increase_size_2} and cannot complete its invocation while the
barrier remains active. Since the number of simultaneously
active processes is bounded, only finitely many such pending
registrations can accumulate. Similarly, an active process
that invokes \texttt{await} reaches
\bfs\ after a finite number of its own
steps and cannot complete the invocation before the barrier
is deactivated.

Because $E$ is admissible, infinitely many steps after
configuration $C$ execute instructions of pending barrier
operations. The preceding observations imply that some
pending \texttt{await} or \texttt{register} invocation must
take sufficiently many steps to reach
\bfs. Since
$\var{remaining}=0$, that process eventually evaluates
the condition at Line~\ref{line:block_detect_2} as true and attempts the CAS at
Line~\ref{line:block_flip_sense_2}. Under our assumption that Phase~$p$ has not already
been deactivated, the barrier phase is still $p$ and
$\var{sense}\neq\LSB(p)$, hence the CAS
succeeds and deactivates the barrier. This contradicts the
assumption that Phase~$p$ is never deactivated.

Therefore, a deactivation step for Phase~$p$ eventually
occurs, and the \emph{progress on completion} property is
satisfied.
\end{proof}

\section{Implementing the standard barrier using the dynamic barrier with idle time} \label{sec:reduction_standard_barrier}

\begin{algorithm*}[!t]
\caption{Static barrier implementation using dynamic barrier with idle time} \label{alg:standard_barrier}
\begin{flushleft} 
\begin{minipage}{\textwidth} 
\begin{algorithmic} [1]
\PROCEDURE{wait} \label{alg:await}
\IF [First phase: register the process] {$\var{counter} < N$} \label{line:wait_check_phase_zero}
\STATE $\var{register}()$\label{line:wait_register}
\STATE $\textsc{FetchAndAdd}(\var{counter}, 1)$\label{line:wait_increase_count}
\ENDIF \label{line:wait_end_check_phase}
\WHILE [Wait until all processes have registered] {$\var{counter} < N$} \label{line:wait_for_all_processes}
\item[]
\ENDWHILE
\STATE $\var{res} \gets \var{false}$
\IF [Check that {\tt trigger} has not yet been invoked] {$\var{myPhase} == \var{phase}$} \label{line:wait_check_trigger}
\STATE $\var{res} \gets \textsc{CAS}(\var{flag}, \var{false}, \var{true})$\label{line:wait_test_set_flag}
\ENDIF
\IF [Ensure that only one process enters the critical section] {$\var{res}$} \label{line:wait_critical_start}
\IF [Check that no other process has executed {\tt trigger}]{$\var{myPhase} == \var{phase}$} \label{line:wait_check_trigger_critical}
\STATE $\var{trigger}()$ \label{line:wait_call_trigger}
\ENDIF
\STATE $\var{flag} \gets \var{false}$ \COMMENT{Reset the flag for the next phase} \label{line:wait_set_flag_false}
\ENDIF \label{line:wait_critical_end}
\item [] \COMMENT{Block until {\tt trigger} has completed and all processes have registered}
\WHILE {$\var{myPhase} == \var{phase}$} \label{line:wait_block_until_done}
\item[]
\ENDWHILE
\STATE $\var{await}()$ \label{line:wait_call_await}
\RETURN
\ENDPROCEDURE
\end{algorithmic}
\end{minipage}
\end{flushleft}
\end{algorithm*}

In this appendix, we show that the dynamic barrier with idle time extends the static barrier. 
In the standard barrier, processes call {\tt wait} (or {\tt await}) and block until all processes have arrived. In our barrier, each phase is split into two parts: one during which the barrier blocks progress and one during which it does not. We now show that our barrier can implement the standard static-barrier interface. We reproduce the standard interface by defining a {\tt wait} function that blocks the caller until all processes have invoked {\tt wait}. The code appears in Algorithm~\ref{alg:standard_barrier}. We next analyze the algorithm and explain the design choices.

A key complication is that once the barrier is deactivated in phase $p$, it will not block again until {\tt trigger} is called. Hence, we cannot implement {\tt wait} by simply invoking {\tt await}. To address this, we introduce a dedicated variable $\var{flag}$ (initialized to {\em false}) to elect a single process to execute {\tt trigger} in each phase, while ensuring that all other processes delay their call to the barrier’s {\tt await} until the phase has advanced. As in the static setting, we assume the number of processes $N$ is known. To ensure all processes are registered before any process invokes {\tt await}, we keep a counter of registered processes and, before proceeding to the rest of the method, we confirm that all $N$ processes are registered (Line~\ref{line:wait_for_all_processes}).

At Line~\ref{line:wait_check_phase_zero}, we check whether $\var{counter} < N$. Processes need to block for registration only during their first invocation of {\tt wait}. In later phases all processes are already active. If the condition evaluates to true, the process registers (Line~\ref{line:wait_register}) and increments the $\var{counter}$. Next, at Line~\ref{line:wait_check_trigger}, we test whether {\tt trigger} has already completed by checking whether $\var{myPhase} = \var{phase}$; equality indicates that {\tt trigger} has \emph{not} yet been invoked for this round of synchronization. If so, the process attempts to set $\var{flag}$ to $\var{true}$ (Line~\ref{line:wait_test_set_flag}). This acts as a lock; since processes should not spin on it, a {\em try-lock} would suffice. A process that fails to set $\var{flag}$ to $\var{true}$ proceeds to Line~\ref{line:wait_block_until_done}, where it waits until some process executes {\tt trigger} and all processes have registered. Once these conditions hold, the process safely calls {\tt await} (Line~\ref{line:wait_call_await}): the barrier phase then exceeds its local phase, so {\tt await} will block, and because all $N$ processes are active, deactivation will occur only after all have invoked {\tt await}.

If a process succeeds in setting $\var{flag}$ to $\var{true}$, it is the only process that executes the code between Lines~\ref{line:wait_critical_start} and~\ref{line:wait_critical_end}. At the end of this critical section, the process resets $\var{flag}$ to {\em false} (Line~\ref{line:wait_set_flag_false}) to prepare for the next phase. This reset could allow multiple processes to enter the critical section within the same phase; to prevent multiple {\tt trigger} calls before deactivation, we check at Line~\ref{line:wait_check_trigger_critical} that the process’s local phase still matches the barrier phase before invoking {\tt trigger} at Line~\ref{line:wait_call_trigger}. Because only one process executes this critical section at a time, no other process in the section can change the barrier phase before the check and the call to {\tt trigger}. Once the first process in a synchronization round invokes {\tt trigger}, any subsequent process entering the critical section in the same round observes that the barrier phase exceeds its local phase and therefore does not invoke {\tt trigger} again.

Thus, the dynamic barrier with idle time can emulate a traditional static barrier.

\section{Evaluation}
\label{sec:evaluation_full}

We implemented both designs of the dynamic barrier with idle time presented in this paper (Section~\ref{sec:first_algorithm} and Appendix~\ref{sec:impl}) in Java using atomic variables to realize the shared-memory primitives assumed by the algorithms. We then evaluated them using two microbenchmarks, following common barrier-evaluation practice~\cite{10.1007/978-3-642-11515-8_4,
10.1007/BF02577741,10.1145/106972.106999,
10.1145/103727.103729,9556046}.
The first benchmark measures the cost of using the dynamic barrier with idle time to emulate traditional barrier synchronization. The second benchmark measures the idle-path overhead of periodically invoking \texttt{await} while the barrier is inactive, as occurs in the intended usage model. The purpose of these experiments is not to compete with specialized barrier implementations, but to characterize the
overhead of supporting the additional semantics of the dynamic
barrier with idle time, and, in particular, the cost of its idle path.

\paragraph{Platform.}

The experiments were conducted on a dual-socket Intel Xeon Gold 6338 server (2.0 GHz) with 64 physical cores, 32 per socket, and 256 GiB of memory distributed across two NUMA nodes. Hyper-threading was enabled; using taskset, each benchmark process was restricted to one logical CPU per physical core. The system ran Ubuntu 24.04 LTS, and the code was compiled and run with OpenJDK 21.0.10. We evaluated power-of-two thread counts from 2 to 64 in the barrier-synchronization benchmark and from 2 to 32 in the idle-path benchmark. In the barrier-synchronization benchmark, the process was restricted to all 64 physical cores, and thread placement within this set was determined by the operating system scheduler. In the idle-path benchmark, a run with T threads was restricted to the first T physical cores, all on the same socket.

\subsection{Barrier-Synchronization Performance}
\label{sec:barrier-performance}

\begin{figure}[t]
  \centering
  \includegraphics[width=\columnwidth]{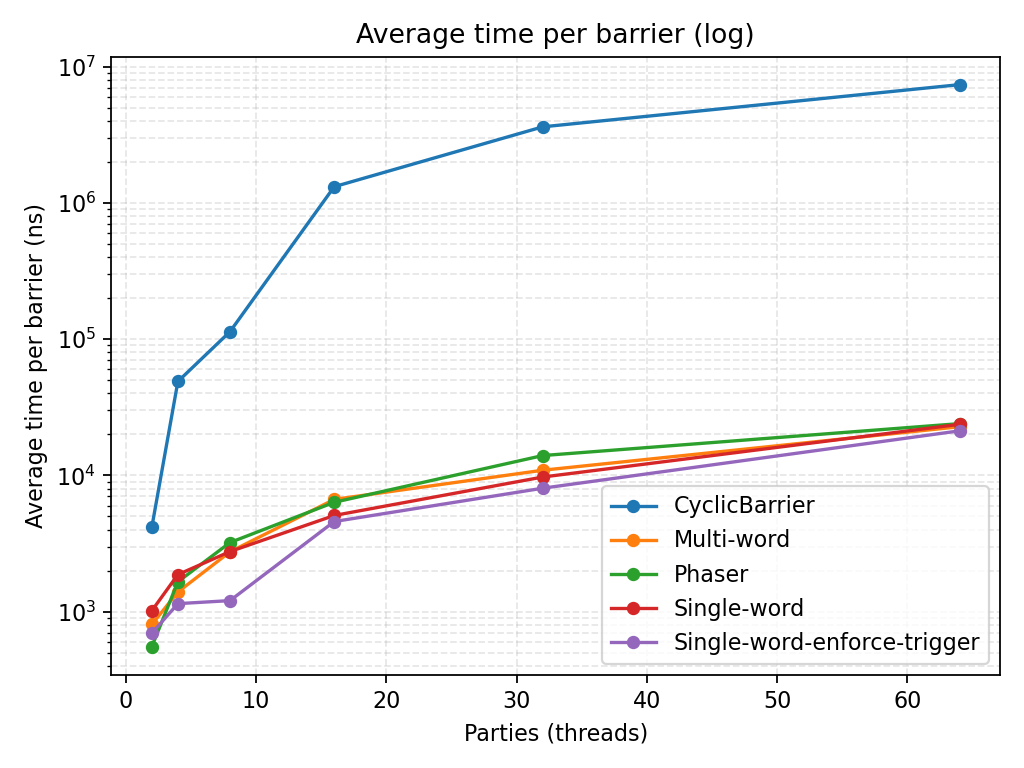}
  \caption{Average time per barrier synchronization, in nanoseconds, on a
  logarithmic scale.}
  \label{fig:barrier_mesure}
  \Description{Average time per barrier synchronization for the evaluated
  implementations as the number of participating threads increases.}
\end{figure}

\paragraph{Methodology.}
We compared the reduction of each design to a static barrier
(Appendix~\ref{sec:reduction_standard_barrier}) against Java's centralized
\texttt{CyclicBarrier}~\cite{javaBarrier} and
\texttt{Phaser}~\cite{javaPhaser}, both from the
\texttt{java.util.concurrent} package.
We additionally evaluated a variant of the single-word design in which the
preconditions of \texttt{trigger} are enforced
(Appendix~\ref{sec:enforce_trigger_cond}). This variant eliminates the need
to separately coordinate the selection of the process that invokes \texttt{trigger} in the reduction to a static barrier.

For each barrier type and thread count, we performed $10{,}000$ warm-up synchronization rounds, followed by $500{,}000$ measured rounds. We report the average synchronization time, computed by dividing the total measured execution time by the number of measured rounds. Each configuration was executed once.

\paragraph{Results.}
Figure~\ref{fig:barrier_mesure} reports the average time per synchronization.
As explained in Appendix~\ref{sec:reduction_standard_barrier}, emulating a
static barrier requires an additional synchronization stage: the threads
first wait for one process to invoke \texttt{trigger}, and invoke
\texttt{await} only after observing that the trigger has occurred. Thus, this
benchmark does not represent the primary intended use of the dynamic barrier
with idle time. Rather, we use \texttt{Phaser} and \texttt{CyclicBarrier} as
reference points for assessing the overhead introduced by the additional
functionality of our abstraction. The results indicate that this overhead is
modest: the synchronization times of our implementations remain in the same
general range as those of \texttt{Phaser} across the evaluated thread counts.
The relative ordering varies with the thread count: \texttt{Phaser} requires the least time at two threads, and the single-word design with enforced trigger preconditions requires the least time at four or more threads. \texttt{CyclicBarrier} exhibits higher synchronization times in this
particular benchmark.

The observed differences are consistent with the synchronization mechanisms
used by the respective implementations. \texttt{CyclicBarrier} serializes
arrivals through a shared lock, whereas \texttt{Phaser} and our
implementations rely primarily on atomic updates to shared state. Under
contention, CAS-based updates may require retries, while the \FAA-based
counter updates used in our implementations do not. All of these approaches
nevertheless generate cache-coherence traffic on shared state. These results
are intended only to provide context for the overhead of our implementations,
rather than to establish a general performance ranking among the primitives.

\subsection{Idle-Path Overhead}
\label{sec:idle-overhead}

In the intended usage of the dynamic barrier with idle time, processes
periodically call \texttt{await} to determine whether a synchronization
episode has been requested. In the common case, the barrier is inactive:
\texttt{await} reads the barrier state, observes that no episode is pending,
and immediately returns without writing, blocking, or contending with
another process. This experiment measures the cost of performing this check rather than omitting it.

\paragraph{Workload}
Each worker repeatedly invokes \texttt{await} and then performs one pass
over a private array:

\begin{verbatim}
for (int r = 0; r < reps; r++) {
    barrier.await();
    long s = 0;
    for (int i = 0; i < data.length; i++)
        s += data[i] ^ r;
    checksum += s;
}
\end{verbatim}

The array length is selected so that one iteration takes approximately
100\,ns, to model frequent polling by a mutator. The dependence on
$r$ prevents the JIT compiler from recognizing the inner computation as
loop-invariant and moving it outside the measured loop.

We evaluate three modes: none, in which the check is omitted; the single-word implementation; and the multi-word implementation. The \emph{none} mode serves as the baseline, so the difference between each implementation and \emph{none} mode measures the total overhead of periodically invoking \texttt{await} while the barrier is inactive.

\paragraph{Methodology.}
Each mode is measured in a separate JVM.
For each thread count and array size, we discard the results from one trial JVM and rotate the execution order of the modes across repetitions. Each JVM performs five warm-up runs
followed by 20 measured runs of 2{,}000{,}000 iterations. Since scheduling
and background activity can increase execution time but cannot reduce the
intrinsic cost of the check, we report the minimum over all measured runs from four JVMs per mode. We use three array sizes (272, 320, and 368), thread counts from
2 to 32, and the JVM flag \texttt{-XX:-UseSuperWord}. This flag disables
automatic vectorization, avoiding changes to the optimization of the
surrounding workload and isolating the cost of the idle check. Each reported
result is based on 160 million measured iterations.

\paragraph{Results.}
Figure~\ref{fig:idle-await-cost} shows that an idle \texttt{await} incurs approximately 0.6 ns of overhead on average, and between 0.4 and 0.8 ns at every thread count from 2 to 32. This value represents the incremental cost within the approximately 100 ns workload, rather than the latency of a standalone \texttt{await} invocation. Across all thread counts and array sizes, the single-word implementation adds 0.582 ns on average, with measurements between 0.462 and 0.710 ns, while the multi-word implementation adds 0.612 ns, with measurements between 0.365 and 0.771 ns.

The similar performance of the two implementations is expected because, while the barrier is idle, both implementations read only the barrier state and return, without modifying
shared state or blocking. The difference between the two implementations is at most about 0.06 ns at any thread count, and its sign is not consistent across thread counts. The agreement between the two
implementations therefore corroborates the measured idle-path overhead, but
does not establish that either representation is faster.

\section{Memory-Consistency Considerations} \label{app:memory_model}

The formal proof assumes the atomic shared-memory semantics defined in Section~\ref{sec:perliminaries_form}. We now explain how the pseudocode maps to the x86 TSO memory model.

In Algorithm~\ref{alg:simple_alg}, the store to \var{phaseTransition} may remain temporarily in the triggering process's store buffer. Nevertheless, the subsequent read of \var{phaseTransition} in \texttt{helpTrigger} observes this store through store-buffer forwarding. A registering process may temporarily observe the previous value of \var{phaseTransition}, in which case it simply does not help with the transition; this does not affect correctness because the triggering process invokes \texttt{helpTrigger} itself. Moreover, the CAS that advances \var{barrierState} is implemented using a locked RMW instruction, which orders the preceding store to \var{phaseTransition} before the new barrier phase becomes globally visible. Therefore, Algorithm~\ref{alg:simple_alg} requires no explicit memory fence under x86 TSO.

In Algorithm~\ref{alg:main_alg_2}, the \FAA\ and CAS operations are likewise implemented using locked RMW instructions. These operations order preceding and subsequent memory accesses. Consequently, the read of \var{remaining} at Line~\ref{line:trigger_check_active_threads_2} cannot be reordered before the \FAA\ that increments \var{phase} at Line~\ref{line:trigger_increase_phase_2}, and the phase read at Line~\ref{line:register_read_phase_2} cannot be reordered before the \FAA\ that increments \var{size} at Line~\ref{line:register_increase_size_2}. Therefore, no explicit memory fence is required under x86 TSO.

On architectures with weaker memory-consistency models, additional ordering constraints may be required. Their exact form depends on the memory-order semantics provided for the RMW, read, and write operations on the target architecture.

\section{Enforcing the trigger precondition} \label{sec:enforce_trigger_cond}

\begin{algorithm*}
\caption{Required changes to the barrier methods} \label{alg:appendix_b}
\begin{flushleft} 
\begin{minipage}{\textwidth} 
\begin{algorithmic} [1]

\PROCEDURE{blockUntilInactive}
\STATE $\cdots$
\STATE $\cdots$
    \IF {$\var{remaining} == 0$} \label{line:block_detect_appendix_b}
    \item [] \COMMENT{Flip the $\var{sense}$ and the $\var{triggerPending}$ flag}
          \STATE $\textsc{CAS}(\langle \var{sense}, \var{triggerPending}, \var{phase} \rangle, \langle !\LSB(\var{myPhase}), 1, \var{myPhase} \rangle, $ $\langle \LSB(\var{myPhase}), 0, \var{myPhase} \rangle)$ \label{line:block_flip_sense_appendix_b}
\ENDIF
\STATE $\cdots$
\ENDPROCEDURE

\PROCEDURE{trigger}
\STATE $\langle -, -, \var{localPhase}\rangle \gets \langle \var{sense}, \var{triggerPending}, \var{phase}\rangle$ 
\IF{$\textsc{CAS}(\langle \var{sense}, \var{triggerPending}, \var{phase} \rangle,  \langle \LSB(\var{localPhase}), 0, \var{localPhase} \rangle , \langle \LSB(\var{localPhase}), 1, \var{localPhase} \rangle)$ } \label{line:check_active_is_false_trigger_appendix_b}
\STATE $\cdots$
\STATE $\cdots$

\STATE $\langle -, -, \var{localPhase}\rangle
    \gets
    \FAA(
        \langle \var{sense}, \var{triggerPending}, \var{phase}\rangle,
        \langle 0,0,1\rangle)$ \label{line:trigger_increase_phase_appendix_b}\COMMENT{Increment $\var{phase}$ and record its previous value}
\STATE $\var{localPhase} \gets \var{localPhase} + 1$

\IF {$\var{remaining} == 0$}
\item [] \COMMENT{Flip sense and the $\var{triggerPending}$ flag}
\STATE $\textsc{CAS}(\langle \var{sense}, \var{triggerPending}, \var{phase} \rangle ,\langle !\LSB(\var{localPhase}), 1, \var{localPhase} \rangle ,\langle \LSB(\var{localPhase}), 0, \var{localPhase} \rangle)$ \label{line:trigger_flip_sense_appendix_b}
\ENDIF
\STATE $\cdots$
\ENDIF
\ENDPROCEDURE

\end{algorithmic}
\end{minipage}
\end{flushleft}
\end{algorithm*}

Notably, the trigger method as defined in Section~\mref{sec:dynamic-barrier} requires that it be invoked at most once in a phase, and that the barrier is inactive. This can be enforced outside the barrier methods by the user of the barrier, but can also be enforced by altering the barrier methods slightly. In this appendix, we show the transformation to enforce this requirement via the barrier methods. We consider Algorithm~\ref{alg:main_alg_2}, presented in Appendix~\ref{sec:impl}, and describe the required changes. Similar changes can be made to Algorithm~\ref{alg:simple_alg} to enforce the {\tt trigger} precondition in that algorithm as well. The changes are presented in Algorithm~\ref{alg:appendix_b}.

We modify the word containing $\var{phase}$ and $\var{sense}$ to include an additional bit (thereby reducing the $\var{phase}$ field to the first 62 bits of the word). Bit~63 will be referred to as the $\var{triggerPending}$ bit, and bit~64 remains the $\var{sense}$ bit, as in the original algorithm. We will use the $\var{triggerPending}$ bit to enforce the requirements.

This extension protects the barrier state from concurrent invocations of \texttt{trigger}. It does not change the abstract precondition that at most one invocation is permitted per phase. If multiple processes nevertheless invoke \texttt{trigger} concurrently, only the invocation that successfully sets \var{triggerPending} performs the phase transition. The other invocations return without affecting the abstract barrier state.

We begin by guarding the entire {\tt trigger} method with the condition at Line~\ref{line:check_active_is_false_trigger_appendix_b}. If the CAS is successful, the process executes {\tt trigger}, and otherwise it returns immediately.

This change ensures that if multiple processes attempt to invoke trigger in a phase while the barrier is inactive (note the use of $\var{sense}=\LSB(\var{localPhase})$), only one of them succeeds in the CAS and executes the rest of trigger. We need only ensure that the $\var{triggerPending}$ bit does not prevent the next phase from being triggered. To do so, we clear the $\var{triggerPending}$ flag when the barrier is deactivated. Therefore, the remaining changes affect the barrier-deactivation code. We first modify the deactivation in {\tt trigger}. Because the implementation no longer relies on the user to enforce that {\tt trigger} is not invoked concurrently, when the phase is incremented, a local copy must be stored, to ensure that if a deactivation is required, it happens at the correct phase. Therefore, the changes in trigger are to Lines~\mref{line:trigger_increase_phase_2}--\mref{line:trigger_flip_sense_2} in the original algorithm, and they are shown at Lines~\ref{line:trigger_increase_phase_appendix_b}--\ref{line:trigger_flip_sense_appendix_b} in Algorithm~\ref{alg:appendix_b}. 

The corresponding change to the deactivation in \\ \bfs\ (Line~\mref{line:block_flip_sense_2} in the original algorithm), which occurs outside {\tt trigger}, is shown at Line~\ref{line:block_flip_sense_appendix_b} of Algorithm~\ref{alg:appendix_b}.

These changes preserve the reason for using a CAS during
deactivation: a delayed process must not deactivate a later phase.
In addition, because $\var{triggerPending}$ is cleared only upon deactivation, the CAS must succeed only when
$\var{triggerPending}=1$.

\end{document}